\pdfoutput=1
\documentclass[preprint,notitlepage,superscriptaddress,frontmatterverbose,amsmath,amssymb,aps,prd,floatfix,nofootinbib]{revtex4-2}
\usepackage{booktabs,longtable}
\usepackage[T1]{fontenc}
\usepackage{graphicx}
\usepackage[bookmarks, breaklinks, colorlinks,urlcolor=black, citecolor=red, linkcolor=blue]{hyperref}
\usepackage{orcidlink}
\usepackage{mathtools}
\usepackage{booktabs}
\usepackage{xcolor}
\usepackage{tikz}
\usetikzlibrary{arrows.meta}

\allowdisplaybreaks
\usepackage{makecell}
\newcommand{\Done}{D_1}
\newcommand{\Dst}{D^{*}}

\begin{document}
\title{Angular observables in the five-body decay \\ $\bar B\to D_1(\to D^*(\to D\pi)\pi)\ell^-\bar{\nu}_\ell$ }

\author{Nilakshi Das\,\orcidlink{0000-0002-5824-3094}}
\email{nilakshi.das@iitgn.ac.in}
\affiliation{Indian Institute of Technology Gandhinagar, Department of Physics, \\ Palaj, Gandhinagar 382055, Gujarat, India}

\author{Tejhas Kapoor\,\orcidlink{0000-0001-5726-3037}}
\email{kapoor@lpccaen.in2p3.fr}
\affiliation{LPC Caen, Normandie Univ, ENSICAEN, UNICAEN, CNRS/IN2P3, 6 boulevard Maréchal Juin, Caen, 14050 France}

\author{Rusa Mandal\,\orcidlink{0000-0001-8053-6881}}
\email{rusa.mandal@iitgn.ac.in}
\affiliation{Indian Institute of Technology Gandhinagar, Department of Physics, \\ Palaj, Gandhinagar 382055, Gujarat, India}

\begin{abstract}

We present the angular distribution of the cascade decay $\bar B\to D_1(2420)(\to D^*(\to D\pi)\pi)\ell^-\bar\nu_\ell$ in the Standard Model, using the helicity-amplitude formalism with full dependence on the charged-lepton mass. The strong decay $D_1\to D^*\pi$ is described by two complex helicity couplings, which allow for an $S$-wave admixture, with a relative strong phase, to the $D$ wave that is exact in the heavy-quark limit. The six-fold differential rate is expressed in terms of 65 angular structures. Parity in the strong decays implies 25 linear relations among their coefficients, leaving 40 linearly independent combinations, of which 29 are $CP$-even and 11 are $CP$-odd. The latter give rise to $CP$ asymmetries that constitute null tests of the Standard Model.
The $S$--$D$ strong phase generates $\hat T$-odd, $CP$-even observables that have no counterpart in $\bar B\to D^*\ell^-\bar\nu_\ell$. We propose observables that require only one-dimensional fits or angular asymmetries. Suitable ratios determine the $D_1\to D^*\pi$ couplings without form-factor input. Using light-cone sum-rule (LCSR) form factors, we find $R(D_1)\simeq0.10$--$0.11$ for the two LCSR solutions, whereas the longitudinal $D_1$ polarization fraction and the angular asymmetry $A_\phi^C$ for $\ell=\mu$, and the forward--backward asymmetry $A_{FB}^\ell$ for $\ell=\tau$ clearly discriminate between them. With the $S$--$D$ mixing parameters measured by LHCb, the $\hat T$-odd asymmetry $A_\phi^T$ reaches up to about $10^{-2}$, providing a direct probe of the $D_1\to D^*\pi$ strong phase.

\end{abstract}

         \maketitle
\newpage

\section{Introduction}

The charged-current transition $b\to c\ell^-\bar{\nu}_\ell$ has drawn significant attention due to the long-standing discrepancies observed in the ratios of branching fractions with different lepton flavors,
\begin{equation}
R(D^{(*)})=\frac{\mathcal B(\bar B\to D^{(*)}\tau^-\bar{\nu}_\tau)}{\mathcal B(\bar B\to D^{(*)}\ell^-\bar{\nu}_\ell)}\,,\qquad \ell=e,\mu\,.
\label{eq:RD}
\end{equation}
In these ratios, the dependence on $|V_{cb}|$ cancels, as do most of the hadronic and experimental uncertainties, which makes them clean tests of lepton-flavor universality. The current world averages, $R(D)=0.359\pm0.024$ and $R(D^*)=0.280\pm0.011$, both lie above the Standard Model (SM) predictions, and the combined tension is at the level of about $3\sigma$~\cite{HeavyFlavorAveragingGroupHFLAV:2024ctg,HFLAV:ICHEP2026}. The measured $\tau$ polarization and the $D^*$ longitudinal polarization fraction offer further handles on the underlying dynamics~\cite{Belle:2017ilt, LHCb:2023ssl}. Full angular analyses of $\bar B\to D^*(\to D\pi)\ell^-\bar{\nu}_\ell$ have therefore emerged as powerful tools to disentangle possible new-physics (NP) effects from hadronic uncertainties~\cite{Duraisamy:2013pia, Blanke:2018yud, Blanke:2019qrx, Bhattacharya:2019olg, Becirevic:2019tpx, Mandal:2020htr, Bhattacharya:2022bdk, Fedele:2023ewe, Kapoor:2024ufg, Bhattacharya:2024zog, Das:2026uyt, Bhattacharya:2026ypa}.

While these modes involve the lowest-lying pseudoscalar and vector mesons in the final state, the excited charmed mesons carry the same weak-interaction information. The orbitally excited ($L=1$) charmed mesons, collectively known as $D^{**}$ mesons, are grouped into two heavy-quark doublets according to the total angular momentum of the light degrees of freedom, $j_q=1/2$ and $j_q=3/2$, as shown in Table~\ref{tab:spectr}. In the heavy-quark limit, the $j_q=3/2$ states $(D_1,D_2^*)$ decay to $D^{(*)}\pi$ in a $D$ wave and are narrow, whereas the $j_q=1/2$ states $(D_0^*,D_1')$ decay in an $S$ wave and are broad~\cite{Isgur:1991wq}. The spectroscopy of the excited charmed mesons is still far from firmly established in some cases, because the large widths of the $j_q=1/2$ states make them hard to separate from each other and from non-resonant $D^{(*)}\pi$ production~\cite{Du:2020pui}.

Semileptonic $\bar B\to D^{**}\ell^-\bar{\nu}_\ell$ decays are relevant for several reasons. First, the sum of the measured exclusive branching fractions to $D$, $D^*$ and $D^{**}$ falls short of the inclusive $\bar B\to X_c\ell^-\bar{\nu}_\ell$ rate. Precise knowledge of the $D^{**}$ channels is required to close this ``gap''~\cite{Herren:2026pni}, which in turn affects the determination of $|V_{cb}|$ and the long-standing tension between its inclusive and exclusive extractions. Second, $\bar B\to D^{**}\ell^-\bar{\nu}_\ell$ decays, with the $D^{**}$ decaying to $D^{(*)}\pi$ and a soft pion missed, are among the dominant backgrounds to the $R(D^{(*)})$ measurements, and their composition and kinematic shapes are an important source of systematic uncertainty~\cite{HeavyFlavorAveragingGroupHFLAV:2024ctg}. Third, the ratios $R(D^{**})$ provide independent tests of lepton-flavor universality with different sensitivity to the Lorentz structure of possible NP contributions. 

From the theoretical perspective, these charged-current decays are relatively clean compared with neutral-current \(B\) decays, which receive non-local contributions from charm loops \cite{Khodjamirian:2010vf, Gubernari:2020eft, AlamKhan:2025mgb}. Here the major source of uncertainty arises from the transition form factors. These are first calculated in HQET~\cite{Leibovich:1997em} where the two $1^+$ states can easily be separated due to their different light-quark angular momentum $j_q$. However, for a finite $c$-quark mass the two $1^+$ states mix in the observed $D_1$ and $D_1^\prime$ mesons, making the  leading-order HQET relations inadequate for these mesons. Recently, the relevant $ B\to D^{**}$ form factors have been computed using light-cone sum rules (LCSRs) in Refs.~\cite{Gubernari:2022hrq, Gubernari:2023rfu}. In Ref.~\cite{Gubernari:2022hrq} this issue has been resolved by using two linear combinations of interpolating currents obtained from the two-point sum rules for the decay constants. 

\begin{table}[t]
\centering
\begin{tabular}{lcccc}
\toprule
Meson & $j_q$ & $J^P$ & Mass [MeV] & Width [MeV] \\
\midrule
$D$ & $\tfrac12$ & $0^-$ & $1864.84\pm0.05$ & -- \\
$\Dst(2007)$ & $\tfrac12$ & $1^-$ & $2006.85\pm0.05$ & $<2.1$ \\
\midrule
$D_0^*(2300)$ & $\tfrac12$ & $0^+$ & $2343\pm10$ & $229\pm16$ \\
$D_1(2430)\equiv D_1'$ & $\tfrac12$ & $1^+$ & $2412\pm9$ & $314\pm29$ \\
\midrule
$D_1(2420)\equiv D_1$ & $\tfrac32$ & $1^+$ & $2422.1\pm0.6$ & $31.3\pm1.9$ \\
$D_2^*(2460)$ & $\tfrac32$ & $2^+$ & $2461.1\pm0.8$ & $47.3\pm0.8$ \\
\bottomrule
\end{tabular}
\caption{Ground-state and lowest orbitally excited charmed mesons~\cite{ParticleDataGroup:2024cfk}. For the $D$, $\Dst$, $D_1'$, $D_1$ and $D_2^*$, the neutral states are given. The width of the $\Dst(2007)^0$ is an upper limit at 90\% confidence level.}
\label{tab:spectr}
\end{table}

Among the $D^{**}$ states, the narrow $D_1(2420)$ is experimentally clean, as it decays predominantly via $D_1\to D^*\pi$ with $D^*\to D\pi$. This leads to a five-body final state that is rich in angular information. The $\bar B\to D_1(\to D^*(\to D\pi)\pi)\ell^-\bar{\nu}_\ell$  decay has been observed at BaBar~\cite{BaBar:2008dar,BaBar:2015zkb} and Belle~\cite{Belle:2022yzd}.  The complete angular distribution of this cascade was first derived in Ref.~\cite{Bialas:1993pi}, in terms of 43 angular moments.
In this work, we revisit this decay in the helicity formalism, including lepton-mass effects, and write the distribution in terms of 65 real angular structures, whose coefficients we give explicitly in terms of the $\bar B\to\Done$ helicity amplitudes and the $S$- and $D$-wave amplitudes of $\Done\to\Dst\pi$. These 65 structures correspond to the real and imaginary parts of the 43 moments, which are complex in general. All coefficients are products of strong- and weak-amplitude bilinears. They obey 25 linear relations, which reduce the number of linearly independent angular coefficient combinations to 40. Beyond this counting, we classify the observables under $CP$ and naive time reversal, and identify the role of the strong phase between the $S$ and $D$ waves, which gives rise to classes of observables absent in $\bar B\to\Dst\ell^-\bar\nu_\ell$. We further relate the distribution to that of $\bar B\to\Dst\ell^-\bar\nu_\ell$, and propose observables that do not require a full angular analysis, including some that rely on the $\Dst\pi$ system alone and are thus accessible also for $\ell=\tau$. Using the LCSR form factors of Ref.~\cite{Gubernari:2022hrq}, we provide SM predictions for these observables, and find that some of them can discriminate between the two solutions for the form factors obtained there.

The paper is organized as follows. In Section~\ref{sec:theory}, we set up the framework, derive the six-fold differential distribution, and determine the number of independent observables. In Section~\ref{sec:obs}, we derive the one-dimensional angular distributions, discuss the parameters of the strong decay $\Done\to\Dst\pi$, define a set of angular asymmetries, and classify the observables under $CP$ and time reversal. In Section~\ref{sec:results}, we present the SM predictions for the branching fractions, the one-dimensional observables and the angular asymmetries, for $\ell=\mu$ and $\ell=\tau$. In Section~\ref{sec:Dstcomp}, we compare the observables with those of $\bar B\to\Dst\ell^-\bar\nu_\ell$, and we conclude in Section~\ref{sec:concl}. The form factors and helicity amplitudes, the derivation of the angular distribution, and the complete list of angular coefficients are given in Appendices~\ref{app:FF}, \ref{app:B} and \ref{app:I}, respectively.

\section{Theoretical Framework}
\label{sec:theory}

In this section, we start with the effective Hamiltonian and discuss the theoretical framework of the decay $\bar B\to\Done(\to\Dst(\to D\pi)\pi)\ell^-\bar{\nu}_\ell$, including the assumptions made in this work. Next, we define the kinematic variables and derive the full six-fold differential distribution. Finally, we determine the number of independent angular coefficients.

\subsection{Effective Hamiltonian and kinematics}
\label{sec:setup}

At the $b$-quark mass scale, the relevant effective field theory for the $b\to c\ell^-\bar{\nu}_\ell$ transition in the SM contains a single dimension-six four-fermion operator,
\begin{equation}
\mathcal H_{\rm eff}=\frac{4G_F}{\sqrt2}\,V_{cb}\,O_V^{LL}+{\rm h.c.}\,,\qquad
O_V^{LL}=\big(\bar c\gamma^\mu P_Lb\big)\big(\bar\ell\gamma_\mu P_L\nu_\ell\big)\,,
\label{eq:Heff}
\end{equation}
where $P_{L,R}=(1\mp\gamma_5)/2$. In this work, we consider only the SM contribution.

We derive the differential distribution for the decay $\bar B\to\Done(\to\Dst(\to D\pi)\pi)\ell^-\bar{\nu}_\ell$ using the helicity-amplitude formalism~\cite{Jacob:1959at,Richman:1984gh}, as for $\bar B\to\Dst(\to D\pi)\ell^-\bar{\nu}_\ell$ in Refs.~\cite{Kapoor:2024ufg,Bhattacharya:2024zog,Das:2026uyt,Bhattacharya:2026ypa}. Compared with that case, the strong decay $D_1 \to D^*\pi$ brings in two more
angles, the polar angle $\theta_{D^*}$ and the azimuthal angle $\phi_D$
(as shown in Fig.~\ref{fig:angles}). 
The decay amplitude and the phase-space elements are given in Appendix~\ref{app:B}.

Of the states in Table~\ref{tab:spectr}, the $D_1'$, the $\Done$ and the $D_2^*$ decay to $\Dst\pi$, whereas of the two-body \(D^{(*)}\pi\) channels, \(D_0^*\) decays to \(D\pi\). In the heavy-quark limit, the $(D_0^*,D_1')$ doublet, with light-quark angular momentum $j_q=1/2$, decays in an $S$ wave and is broad, while the $(D_1,D_2^*)$ doublet, with $j_q=3/2$, decays in a $D$ wave and is narrow~\cite{Isgur:1991wq}. These states appear in different partial waves of the hadronic system, as in $\bar B\to K\pi\ell^+\ell^-$ decays outside the $K^*$ window~\cite{Descotes-Genon:2019bud}.

We consider the narrow $D_1(2420)$ only, and treat it and the $\Dst$ in the narrow-width approximation (NWA). Its interference with the broad $D_1'(2430)$, with the $D_2^*(2460)$ and with non-resonant $\Dst\pi$ production is neglected. This interference is found to be sizable in $B^-\to D^{*+}\pi^-\pi^-$~\cite{LHCb:2019juy}, and the study of its effect is left for future work. The decay $\Done\to\Dst\pi$ is described by two complex helicity couplings, $h_0$ and $h_1$, the amplitudes for a $\Dst$ with helicity $0$ and $\pm1$, respectively, where parity gives $h_{-1}=h_{+1}$. They are defined in Eq.~\eqref{eq:Q} and related to the $S$- and $D$-wave amplitudes in Eq.~\eqref{eq:SD}. They allow for a relative strong phase between the $S$- and $D$-wave amplitudes; the mixing analyses of Belle and LHCb find a phase consistent with zero and a non-zero phase, respectively~\cite{Belle:2003nsh,LHCb:2019juy} (see Section~\ref{sec:strong}).  In the heavy-quark limit, the decay is a pure $D$ wave~\cite{Isgur:1991wq, Falk:1995th}. The neutrino is massless, and the full dependence on the charged-lepton mass $m_\ell$ is kept.

The differential rate for this five-body decay can be expressed in terms of six independent kinematic variables: $q^2$, $\theta_\ell$, $\theta_{D_1}$, $\theta_{\Dst}$, $\chi$ and $\phi_D$ as shown in Fig.~\ref{fig:angles}. Here, $q^2=(p_\ell+p_{\bar{\nu}})^2$ is the invariant mass squared of the lepton pair. 

To express the four-momenta of particles, we use one fixed set of axes $(\hat x,\hat y,\hat z)$. In the $\bar B$ rest frame, the $\Done$ moves along $+\hat z$ and the $W^*$ along $-\hat z$, and the $\Done\to\Dst\pi$ decay plane is the $x$--$z$ plane, with $\hat x$ chosen such that the $\Dst$ has a positive $x$ component. With these axes, the unit vectors along the $\Dst$ in the $\Done$ rest frame, along the $\ell^-$ in the $W^*$ rest frame, and along the $D$ in the $\Dst$ rest frame are
\begin{align}
\hat p_{D^*} &= \sin\theta_{D_1}\,\hat x + \cos\theta_{D_1}\,\hat z\,, \\
\hat p_\ell = -\hat p_{\bar\nu} &= \sin\theta_\ell\cos\chi\,\hat x
   + \sin\theta_\ell\sin\chi\,\hat y - \cos\theta_\ell\,\hat z\,,\label{eq:pl} \\
\hat p_D &= \sin\theta_{D^*}\cos\phi_D\,\hat x' + \sin\theta_{D^*}\sin\phi_D\,\hat y'
   + \cos\theta_{D^*}\,\hat z'\,,
\end{align}
where $\hat z' = \hat p_{D^*}$, $\hat y' = \hat y$ and
$\hat x' = \hat y'\times\hat z' = \cos\theta_{D_1}\,\hat x - \sin\theta_{D_1}\,\hat z$
are the axes of the $D^*$ helicity frame, which is reached from the $D_1$ rest
frame by a boost along $\hat z'$.

The polar angles lie in $[0,\pi]$ and the azimuthal angles in $(-\pi,\pi]$. Thus, $\chi$ is the azimuth of the $\ell^-$ about $\hat z$, measured from the half of the $\Done\to\Dst\pi$ plane that contains the $\Dst$, as in the $\bar B\to\Dst(\to D\pi)\ell^-\bar{\nu}_\ell$ analyses of Refs.~\cite{Das:2026uyt,Bhattacharya:2026ypa}. Likewise, $\phi_D$ is the azimuth of the $D$ about $\hat p_{\Dst}$, measured from $\hat x'$. In the following, we use the lepton-mass parameter $\kappa\equiv m_\ell^2/(2q^2)$.

\begin{figure}[!htbp]
\centering\includegraphics[width=0.85\textwidth]{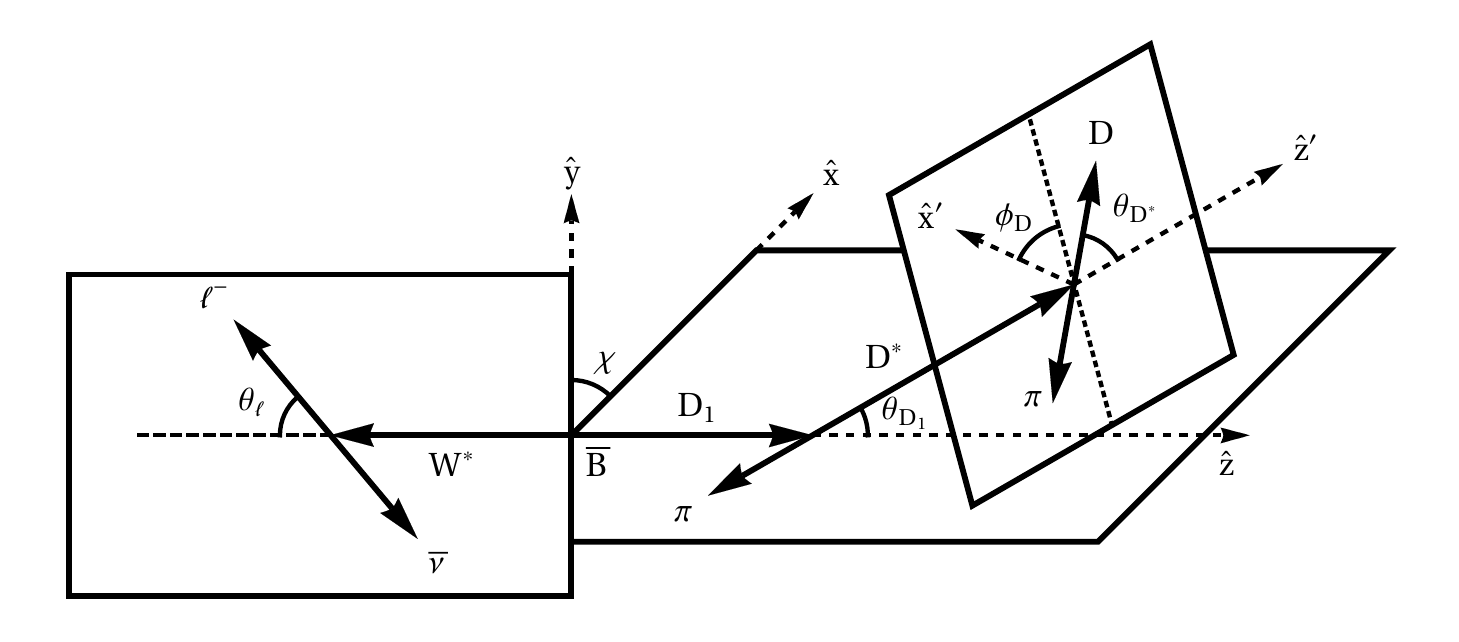}
   \caption{Definition of the helicity angles in $\bar B\to\Done(\to\Dst(\to D\pi)\pi)\ell^-\bar{\nu}_\ell$. The $z$ axis is along the $\Done$ direction in the $\bar B$ rest frame, so the virtual $W^*$ moves along $-z$, and the $x$--$z$ plane is the $\Done\to\Dst\pi$ decay plane. $\theta_{D_1}$ ($\theta_\ell$) is the polar angle of the $\Dst$ ($\ell^-$) momentum relative to the $+z$ ($-z$) axis in the rest frame of its parent $\Done$ ($W^*$), and $\theta_{\Dst}$ is the polar angle of the $D$ relative to the $\Dst$ direction ($\hat z'$) in the $\Dst$ rest frame. $\chi$ is the azimuthal angle about the $z$ axis between the $\Done\to\Dst\pi$ and $W^*\to\ell^-\bar{\nu}_\ell$ decay planes, and $\phi_D$ is the azimuthal angle about $\hat z'$ between the $\Done\to\Dst\pi$ and $\Dst\to D\pi$ decay planes.}
   \label{fig:angles}
\end{figure}

\subsection{Six-fold differential distribution}
\label{sec:dist}

With the decay angles and the momenta defined, we can now obtain the full
six-fold differential decay distribution. The derivation is given in
Appendix~\ref{app:B}. The general differential decay rate, Eq.~\eqref{eq:dGamma}, is given in terms
of the squared amplitude and the phase-space element. Inserting the squared
amplitude of Eq.~\eqref{eq:M2} and the phase-space element of
Eqs.~\eqref{eq:dPi5}--\eqref{eq:NWA} into Eq.~\eqref{eq:dGamma}, we obtain

\begin{equation}
\frac{d^6\Gamma}{dq^2\,d\cos\theta_\ell\,d\cos\theta_{D_1}\,d\cos\theta_{D^*}\,d\chi\,d\phi_D}
= \mathcal{B}_{D_1D^*}\,\frac{27\,\mathcal{N}(q^2)}{32\pi^2 h^2}
\sum_{k=1}^{65} I_k(q^2)\, f_k(\theta_\ell,\theta_{D_1},\theta_{D^*},\chi,\phi_D)\,,
\label{eq:d6G}
\end{equation}

where the $I_k$ and $f_k$ are listed in Table~\ref{tab:fkIk} of
Appendix~\ref{app:I},
$\mathcal{B}_{D_1D^*} \equiv \mathcal{B}(D_1\to D^*\pi)\,\mathcal{B}(D^*\to D\pi)$,
$h^2 \equiv |h_0|^2 + 2|h_1|^2$, and
\begin{equation}
\mathcal{N}(q^2) = \frac{G_F^2 |V_{cb}|^2 |\vec p_{D_1}|\, q^2}{96\pi^3 m_B^2}
\left(1 - \frac{m_\ell^2}{q^2}\right)^2 ,
\label{eq:Nq2}
\end{equation}
with $|\vec p_{D_1}| = \sqrt{\lambda(m_B^2,m_{D_1}^2,q^2)}/(2m_B)$ and the
K\"all\'en function $\lambda(a,b,c)=a^2+b^2+c^2-2(ab+bc+ca)$. The 65 angular
coefficients $I_k(q^2)$, hereafter referred to as the ``$I$ functions'', depend
on the hadronic helicity amplitudes $H_\lambda$ ($\lambda=\pm1,0,t$, with
$H_\pm\equiv H_{\pm1}$), on $h_0$ and $h_1$, and on the lepton-mass parameter
$\kappa$. The $I$ functions are given in
Appendix~\ref{app:I}, and the $H_\lambda$ in terms of the
$\bar B\to\Done$ form factors are given in Appendix~\ref{app:FF}.

Each structure in Eq.~\eqref{eq:d6G} is a product of functions of $\theta_\ell$, $\theta_{D_1}$ and $\theta_{\Dst}$ and of the cosine or sine of $M\chi+b\,\phi_D$. Here, $M$ and $|b|$ are the differences of the $\Done$ and of the $\Dst$ helicities, respectively, in the two interfering amplitudes. Table~\ref{tab:Iclass} groups the $I$ functions accordingly. The 65 structures are linearly independent, so that every $I$ function can in principle be extracted from the full distribution.

\begin{table}[t]
\centering
\renewcommand{\arraystretch}{1.25}
\small
\begin{tabular}{lcccc}
\toprule
Azimuthal dependence & $(M,b)$ & Cosine & Sine & Strong-decay factor\\
\midrule
None & $(0,0)$ & $I_1$--$I_{12}$ & -- & $|h_0|^2$, $|h_1|^2$\\
$\phi_D$ & $(0,1)$ & $I_{13}$--$I_{15}$ & $I_{16}$--$I_{18}$ & ${\rm Re}(h_0h_1^*)$, ${\rm Im}(h_0h_1^*)$\\
$2\phi_D$ & $(0,2)$ & $I_{19}$--$I_{21}$ & -- & $|h_1|^2$\\
$\chi$ & $(1,0)$ & $I_{22}$--$I_{25}$ & $I_{26}$--$I_{29}$ & $|h_0|^2$, $|h_1|^2$\\
$\chi\mp\phi_D$ & $(1,\mp1)$ & $I_{30}$--$I_{33}$, $I_{38}$--$I_{41}$ & $I_{34}$--$I_{37}$, $I_{42}$--$I_{45}$ & ${\rm Re}(h_0h_1^*)$, ${\rm Im}(h_0h_1^*)$\\
$\chi\mp2\phi_D$ & $(1,\mp2)$ & $I_{46}$, $I_{47}$, $I_{50}$, $I_{51}$ & $I_{48}$, $I_{49}$, $I_{52}$, $I_{53}$ & $|h_1|^2$\\
$2\chi$ & $(2,0)$ & $I_{54}$, $I_{55}$ & $I_{56}$, $I_{57}$ & $|h_0|^2$, $|h_1|^2$\\
$2\chi\mp\phi_D$ & $(2,\mp1)$ & $I_{58}$, $I_{60}$ & $I_{59}$, $I_{61}$ & ${\rm Re}(h_0h_1^*)$\\
$2\chi\mp2\phi_D$ & $(2,\mp2)$ & $I_{62}$, $I_{64}$ & $I_{63}$, $I_{65}$ & $|h_1|^2$\\
\bottomrule
\end{tabular}
\caption{The 65 $I$ functions of Eq.~\eqref{eq:d6G}, grouped by the azimuthal function $\cos(M\chi+b\,\phi_D)$ or $\sin(M\chi+b\,\phi_D)$ that they multiply, and the $\Done\to\Dst\pi$ factor that appears in each group.}
\label{tab:Iclass}
\end{table}

Every $I$ function is the product of the strong-decay factor of Table~\ref{tab:Iclass} and a factor bilinear in the $H_\lambda$. In the SM with relatively real $h_0$ and $h_1$, 36 of them are non-zero. The other 29, marked by $\dagger$ in Appendix~\ref{app:I}, require either a weak phase between the $H_\lambda$ (18 functions), a strong phase between $h_0$ and $h_1$ (7 functions), or both (4 functions). In the limit $\theta_{D_1}\to0$, in which the $\Dst$ is emitted along the $\Done$ direction and inherits its helicity, only 16 structures survive. They collapse into 12 distinct angular functions, since $(2\cos\theta_{D_1}-1)(1+\cos\theta_{D_1})$ and $(1+\cos\theta_{D_1})$ coincide at $\theta_{D_1}=0$. With $\chi\to\chi-\phi_D$, $H_\pm\to h_1H_\pm$ and $H_{0,t}\to h_0H_{0,t}$, they reproduce the twelve $J$ functions of $\bar B\to\Dst(\to D\pi)\ell^-\bar{\nu}_\ell$ given in Ref.~\cite{Bhattacharya:2026ypa}, with $\theta_{\Dst}$ in the role of the $\Dst$ helicity angle. A different correspondence, obtained by integrating over $\theta_{\Dst}$ and $\phi_D$, is discussed in Section~\ref{sec:Dstcomp}. If $\chi$ is measured to the side of the $\bar{\nu}_\ell$, or if the transverse amplitudes are taken with $\xi_\lambda=1$ in Eq.~\eqref{eq:xi}, as in Ref.~\cite{Bhattacharya:2019olg}, all terms with an odd multiple of $\chi$ change sign.

\subsection{Independent angular coefficients}
\label{sec:indep}

We note that the 65 angular structures of Eq.~\eqref{eq:d6G} are linearly independent functions of the five angles. The $I$ functions themselves, however, are not: for arbitrary complex $H_\lambda$, $h_0$ and $h_1$ and any $\kappa$, they span a space of dimension 40 only. This has two origins, both visible in the hadronic factor $\mathcal C_\lambda$ of Eq.~\eqref{eq:C}. First, since the $D$ has zero helicity and parity gives $h_{-1}=h_{+1}$, each $\mathcal C_\lambda$ is a linear combination of only two fixed angular functions, with coefficients $h_0$ and $h_1$. Second, parity implies the mirror symmetry
\begin{equation}
\mathcal C_{-1}(\theta_{D_1},\theta_{\Dst},\phi_D)=-\,\mathcal C_{+1}(\theta_{D_1},\theta_{\Dst},-\phi_D)\,,\qquad
\mathcal C_{0}(\theta_{D_1},\theta_{\Dst},\phi_D)=\mathcal C_{0}(\theta_{D_1},\theta_{\Dst},-\phi_D)\,,
\label{eq:mirror}
\end{equation}
under reflection in the $\Done\to\Dst\pi$ plane, which maps the structures with $\chi-b\,\phi_D$ onto those with $\chi+b\,\phi_D$. As a result, the $I$ functions of Appendix~\ref{app:I} obey 25 linear relations,
\begin{equation}
\begin{aligned}
&I_1=I_3+I_{19}\,,\qquad I_5=I_7+I_{20}\,,\qquad I_9=I_{11}+I_{21}\,,\\[2pt]
&I_{38}=-I_{30}\,,\quad I_{39}=I_{31}\,,\quad I_{40}=-I_{32}\,,\quad I_{41}=I_{33}\,,\\
&I_{42}=-I_{34}\,,\quad I_{43}=I_{35}\,,\quad I_{44}=-I_{36}\,,\quad I_{45}=I_{37}\,,\\[2pt]
&I_{46}=-I_{50}=I_{22}\,,\quad I_{47}=-I_{51}=I_{24}\,,\\
&I_{48}=-I_{52}=I_{26}\,,\quad I_{49}=-I_{53}=I_{28}\,,\\[2pt]
&I_{60}=-I_{58}\,,\quad I_{61}=-I_{59}\,,\quad I_{62}=I_{64}=-\tfrac12\,I_{54}\,,\quad I_{63}=I_{65}=-\tfrac12\,I_{56}\,.
\end{aligned}
\label{eq:rel}
\end{equation}

This counting can be compared with that of Ref.~\cite{Bialas:1993pi}, where the distribution is expanded in multipoles and 43 independently measurable moments are found for a $1^+$ resonance. These moments are complex in general (12 real and 31 complex), and counting their real and imaginary parts, after removing the 9 components that vanish by parity, gives exactly the 65 structures of Eq.~\eqref{eq:d6G}. Since all $I$ functions are bilinear in only two strong couplings $h_0$, $h_1$ and in the helicity amplitudes $H_\lambda$, they obey the relations~\eqref{eq:rel}, which reduce the number of linearly independent angular coefficient combinations to 40. 

In terms of the groups of Table~\ref{tab:Iclass}, the structures with $M=0$, $|M|=1$ and $|M|=2$ provide $18$, $16$ and $6$ independent observables, respectively. For real $H_\lambda$ and relatively real $h_0$ and $h_1$, the 36 non-zero $I$ functions span 24 dimensions.

We note that the 25 linear relations in \eqref{eq:rel} are independent of $q^2$. At fixed $\kappa$, the angular coefficients satisfy three
additional linear relations, 
\begin{align}
(1-2\kappa)I_2 = (3+2\kappa)I_6,\quad
(1-2\kappa)I_3 = (3+2\kappa)I_7, \quad
(1-2\kappa)I_{16} = (3+2\kappa)I_{17}\,,
\end{align}
reducing the number of linearly
independent combinations from 40 to 37. 
In the massless-lepton
limit ($\kappa=0$), the following four further linear relations arise, leaving
33 independent combinations.
\begin{align}
I_4 = -I_8, \quad
I_{12} = 0, \quad
I_9 = \frac{1}{2}I_{11}, \quad
I_1 + I_5 = 2I_7.
\end{align}

\section{Angular observables}
\label{sec:obs}
In this section, we construct various observables from the distribution of Eq.~\eqref{eq:d6G}. First, we obtain the $q^2$-distribution and the uni-angular distributions, and describe the parameters of the strong decay $\Done\to\Dst\pi$ that enter them. We then define a
set of angular asymmetries.  Finally, we discuss the $CP$ properties of the observables.

\subsection{\texorpdfstring{Differential distribution in $q^2$ and uni-angular distributions}{Differential distribution in q2 and uni-angular distributions}}
\label{sec:uni}
Integrating Eq.~\eqref{eq:d6G} over all five angles gives the $q^2$-distribution of the full cascade,
\begin{equation}
\frac{d\Gamma}{dq^2}=\mathcal B_{D_1D^*}\,\frac{d\Gamma(\bar B\to\Done\ell^-\bar{\nu}_\ell)}{dq^2}\,,\qquad
\frac{d\Gamma(\bar B\to\Done\ell^-\bar{\nu}_\ell)}{dq^2}=\mathcal N(q^2)\,\mathcal H(q^2)\,,
\label{eq:dGdq2}
\end{equation}
with $\mathcal H\equiv(1+\kappa)\big(|H_+|^2+|H_-|^2+|H_0|^2\big)+3\kappa\,|H_t|^2$. The second relation has the same form as for $\bar B\to\Dst\ell^-\bar{\nu}_\ell$~\cite{Sakaki:2013bfa}. The factor $\mathcal B_{D_1D^*}$ cancels in all normalized observables below. Integrating over four of the five angles, we obtain
the uni-angular distributions as follows.

\begin{align}
\frac{d^2\Gamma}{dq^2\,d\!\cos\theta_\ell}&=\frac{d\Gamma}{dq^2}\Big[\frac12+A_{FB}^\ell\cos\theta_\ell+\frac{1-3\widetilde F_L^{\ell}}{4}\,\frac{3\cos^2\theta_\ell-1}{2}\Big]\,,\label{eq:dthl}\\
\frac{d^2\Gamma}{dq^2\,d\!\cos\theta_{D_1}}&=\frac{3}{2h^2}\,\frac{d\Gamma}{dq^2}\Big[F_L^{D_1}\big(|h_0|^2\cos^2\theta_{D_1}+|h_1|^2\sin^2\theta_{D_1}\big)\nonumber\\
&\hspace{6.6em}+\frac{1-F_L^{D_1}}{2}\big(|h_0|^2\sin^2\theta_{D_1}+|h_1|^2(1+\cos^2\theta_{D_1})\big)\Big]\,,\label{eq:dthD1}\\
\frac{d^2\Gamma}{dq^2\,d\!\cos\theta_{\Dst}}&=\frac{3}{2h^2}\,\frac{d\Gamma}{dq^2}\Big[|h_1|^2\sin^2\theta_{\Dst}+|h_0|^2\cos^2\theta_{\Dst}\Big]\,,\label{eq:dthDst}\\
\frac{d^2\Gamma}{dq^2\,d\chi}&=\frac{1}{2\pi}\,\frac{d\Gamma}{dq^2}\Big[1+S_3^{D_1}\cos2\chi+S_9^{D_1}\sin2\chi\Big]\,,\label{eq:dchi}\\
\frac{d^2\Gamma}{dq^2\,d\phi_D}&=\frac{1}{2\pi}\,\frac{d\Gamma}{dq^2}\Big[1+S_\phi\cos2\phi_D\Big]\,,\label{eq:dphiD}
\end{align}
where $A_{FB}^\ell$ is the forward--backward asymmetry of the charged lepton (forward means the $\ell^-$ moving along the $W^*$ direction in the $W^*$ rest frame), $\widetilde F_L^{\ell}$ is the longitudinal polarization fraction extracted from the $\theta_\ell$ distribution, which coincides with $F_L^{D_1}$ for $\kappa\to0$. $F_L^{D_1}$ is the longitudinal polarization fraction of the $\Done$, and $S_3^{D_1}$, $S_9^{D_1}$ and $S_\phi$ are the coefficients of the azimuthal modulations. They read

\begin{align}
A_{FB}^\ell&=\frac{3\,(4I_9+2I_{10}+2I_{11}+I_{12})}{2h^2\mathcal H}=\frac34\,\frac{|H_-|^2-|H_+|^2-4\kappa\,{\rm Re}(H_0H_t^*)}{\mathcal H}\,,\label{eq:AFB}\\
\widetilde F_L^{\ell}&=\frac13\Big[1-\frac{8\,(4I_5+2I_6+2I_7+I_8)}{h^2\mathcal H}\Big]=\frac{(1-\kappa)|H_0|^2+\kappa\big(|H_+|^2+|H_-|^2+|H_t|^2\big)}{\mathcal H}\,,\label{eq:FLl}\\
F_L^{D_1}&=\frac{(1+\kappa)|H_0|^2+3\kappa|H_t|^2}{\mathcal H}\,,\\
S_3^{D_1}&=\frac{4\,(2I_{54}+I_{55})}{h^2\mathcal H}=-\frac{|h_0|^2-|h_1|^2}{h^2}\,\frac{(1-2\kappa)\,{\rm Re}(H_+H_-^*)}{\mathcal H}\,,\label{eq:S3}\\
S_9^{D_1}&=\frac{4\,(2I_{56}+I_{57})}{h^2\mathcal H}=-\frac{|h_0|^2-|h_1|^2}{h^2}\,\frac{(1-2\kappa)\,{\rm Im}(H_+H_-^*)}{\mathcal H}\,,\label{eq:S9}\\
S_\phi&=\frac{4\,(3I_{19}-I_{20})}{h^2\mathcal H}=\frac{|h_1|^2}{h^2}\,\big(3F_L^{D_1}-1\big)\,.
\label{eq:Sphi}
\end{align}
The $\theta_{\Dst}$ distribution is fixed by the strong decay alone, and the $\cos2\chi$ and $\sin2\chi$ modulations are those of $\bar B\to\Dst\ell^-\bar{\nu}_\ell$ multiplied by $(|h_0|^2-|h_1|^2)/h^2$.

\subsection{$\Done\to\Dst\pi$ strong-decay parameters}
\label{sec:strong}

Since Eq.~\eqref{eq:d6G} is normalized to $\mathcal B_{D_1D^*}/h^2$, the strong decay enters only through the complex ratio $h_0/h_1\equiv r\,e^{i\delta}$, where $r=|h_0/h_1|$ and $\delta$ is the relative strong phase between $h_0$ and $h_1$. In the heavy-quark limit, the light-quark angular momentum $j_q$ is conserved separately, and the decay of the $j_q=3/2$ state $\Done$ into the $j_q=1/2$ state $\Dst$ proceeds in a pure $D$ wave~\cite{Isgur:1991wq}. By Eq.~\eqref{eq:SD}, this gives $h_0/h_1=-2$, i.e., $r=2$ and $\delta=\pi$. An $S$-wave admixture arises at $\mathcal O(\Lambda_{\rm QCD}/m_c)$ from the mixing with the $j_q=1/2$ state $D_1'$~\cite{Falk:1995th}. It changes $r$, while $\delta$ deviates from $\pi$ only if the $S$- and $D$-wave amplitudes have a relative strong phase, since ${\rm Im}(h_0h_1^*)={\rm Im}(A_SA_D^*)/\sqrt2$ by Eq.~\eqref{eq:SD}. The ratio $r$ is constrained by the parameter $A_{D_1}=r^2-1$ of the $\Dst$ helicity-angle distribution, $1+A_{D_1}\cos^2\theta_{\Dst}$, which follows from Eq.~\eqref{eq:dthDst} and holds for any polarization of the $\Done$ once its decay direction is integrated over; the measurements of $A_{D_1}$ are, however, not consistent with each other~\cite{ParticleDataGroup:2024cfk,BaBar:2010zpy,LHCb:2013jjb}.

In the analyses of $B^-\to D^{*+}\pi^-\pi^-$ by Belle and LHCb, the $\Done$ decay amplitude is parametrized as $A^{1S}\sin\omega+A^{1D}\cos\omega\,e^{-i\psi}$, where $A^{1S}$ and $A^{1D}$ are the $S$- and $D$-wave amplitudes, $\omega$ is the mixing angle and $\psi$ a relative phase. Belle and LHCb find (in radians) 
\begin{eqnarray}
\begin{aligned}
&\omega=-0.10\pm0.03\pm0.02\pm0.02~{\rm and }~\psi=0.05\pm0.20\pm0.04\pm0.06~\text{\cite{Belle:2003nsh}}, \\
&\omega=-0.063\pm0.019\pm0.004~{\rm and}~ \psi=-0.29\pm0.09\pm0.07~\text{\cite{LHCb:2019juy}}.
\end{aligned}
\end{eqnarray}
The small mixing angles, together with the narrow width of the $\Done$ (see Table~\ref{tab:spectr}), confirm that the $S$-wave admixture is small. The phase $\psi$ is consistent with zero for Belle, but not for LHCb. To use the LHCb measurement, we identify $A^{1S}$ and $A^{1D}$ with the amplitudes of Eq.~\eqref{eq:SD} up to a common normalization, $A_S\propto\sin\omega$ and $A_D\propto\cos\omega\,e^{-i\psi}$. Using $h^2=|A_S|^2+|A_D|^2$, we obtain
\begin{equation}
\frac{{\rm Im}(h_0h_1^*)}{h^2}
=\frac{\sin2\omega\,\sin\psi}{2\sqrt2}\,,
\qquad
\tan\delta=-\frac{3\sin2\omega\,\sin\psi}
{2\sqrt2\,\cos2\omega+\sin2\omega\,\cos\psi}\,.
\label{eq:LHCbconv}
\end{equation}
For $\omega\to0$, one recovers $\delta=\pi$, and for small $\omega$, $\delta\simeq\pi-\frac{3}{\sqrt2}\,\omega\sin\psi$. The LHCb measurements give
\begin{eqnarray}
\label{eq:phase_vals}
\delta=\pi-0.040\pm0.020, \quad {\rm Im}(h_0h_1^*)/h^2=0.0127\pm0.0062,
\end{eqnarray}
where the uncertainties are obtained by linear error propagation, with the contributions from $\omega$ and $\psi$ added in quadrature. This identification assumes that the $S$- and $D$-wave amplitudes in the two parameterizations have the same normalization and relative sign, and is therefore model dependent. The opposite relative sign would reverse the sign of ${\rm Im}(h_0h_1^*)$.

We work in the heavy-quark limit, $h_0/h_1=-2$, for all numerical predictions involving the strong decay, except the $\hat T$-odd asymmetry $A_\phi^T$ defined in Section~\ref{sec:asym}. Since this asymmetry vanishes in the heavy-quark limit, and the strong-decay amplitudes enter it only through ${\rm Im}(h_0h_1^*)/h^2$, we use the LHCb result $0.0127\pm 0.0062$ (from Eq.~\eqref{eq:phase_vals}) for its prediction.

It is interesting to note that several angular coefficients are proportional to one of the $\Done$ analyzing powers
\begin{equation}
	\alpha_{D_1}\equiv\frac{|h_1|^2-|h_0|^2}{h^2}\,,\qquad \beta_{D_1}\equiv\frac{|h_1|^2}{h^2}\,,
	\label{eq:analysing}
\end{equation}
with $\alpha_{D_1}=-1/2$ and $\beta_{D_1}=1/6$ for a pure $D$ wave, and for a pure $S$ wave $\alpha_{D_1}=0$, so it is the $D$-wave nature of the $\Done$ that makes these observables sensitive to the $H_\lambda$. In this notation, $S_3^{D_1}=\alpha_{D_1}(1-2\kappa)\,{\rm Re}(H_+H_-^*)/\mathcal H$, $S_9^{D_1}=\alpha_{D_1}(1-2\kappa)\,{\rm Im}(H_+H_-^*)/\mathcal H$ and $S_\phi=\beta_{D_1}(3F_L^{D_1}-1)$.

\subsection{Angular asymmetries}

\label{sec:asym}

We see that most of the $I$ functions do not appear in the one-dimensional distributions of Eqs.~\eqref{eq:dthl}--\eqref{eq:dphiD}. For instance, $I_{22}$--$I_{29}$ multiply $\sin2\theta_{D_1}$ (see Table \ref{tab:fkIk}), which is odd under $\theta_{D_1}\to\pi-\theta_{D_1}$ and integrates to zero, so that the $\chi$ distribution of Eq.~\eqref{eq:dchi} contains no $\cos\chi$ or $\sin\chi$ term. Such terms are accessible through asymmetries, obtained by integrating the distribution over sub-ranges of the angles with alternating signs. Writing $d\Omega=d\cos\theta_\ell\,d\cos\theta_{D_1}\,d\cos\theta_{\Dst}\,d\chi\,d\phi_D$, we define

\begin{align}
A_C&=\frac{1}{d\Gamma/dq^2}\int_{-1}^{1}\!d\cos\theta_\ell\Big[\int_0^1-\int_{-1}^0\Big]d\cos\theta_{D_1}\int_{-1}^{1}\!d\cos\theta_{\Dst}\nonumber\\
&\qquad\times\Big[\int_0^{\pi/2}-\int_{\pi/2}^{3\pi/2}+\int_{3\pi/2}^{2\pi}\Big]d\chi\int_0^{2\pi}\!d\phi_D\,\frac{d^6\Gamma}{dq^2\,d\Omega}\,,\label{eq:ACdef}\\
A_T&=\frac{1}{d\Gamma/dq^2}\int_{-1}^{1}\!d\cos\theta_\ell\Big[\int_0^1-\int_{-1}^0\Big]d\cos\theta_{D_1}\int_{-1}^{1}\!d\cos\theta_{\Dst}\nonumber\\
&\qquad\times\Big[\int_0^{\pi}-\int_{\pi}^{2\pi}\Big]d\chi\int_0^{2\pi}\!d\phi_D\,\frac{d^6\Gamma}{dq^2\,d\Omega}\,,\label{eq:ATdef}\\
A_C^\ell&=\frac{1}{d\Gamma/dq^2}\Big[\int_0^1-\int_{-1}^0\Big]d\cos\theta_\ell\Big[\int_0^1-\int_{-1}^0\Big]d\cos\theta_{D_1}\int_{-1}^{1}\!d\cos\theta_{\Dst}\nonumber\\
&\qquad\times\Big[\int_0^{\pi/2}-\int_{\pi/2}^{3\pi/2}+\int_{3\pi/2}^{2\pi}\Big]d\chi\int_0^{2\pi}\!d\phi_D\,\frac{d^6\Gamma}{dq^2\,d\Omega}\,,\label{eq:ACldef}\\
A_T^\ell&=\frac{1}{d\Gamma/dq^2}\Big[\int_0^1-\int_{-1}^0\Big]d\cos\theta_\ell\Big[\int_0^1-\int_{-1}^0\Big]d\cos\theta_{D_1}\int_{-1}^{1}\!d\cos\theta_{\Dst}\nonumber\\
&\qquad\times\Big[\int_0^{\pi}-\int_{\pi}^{2\pi}\Big]d\chi\int_0^{2\pi}\!d\phi_D\,\frac{d^6\Gamma}{dq^2\,d\Omega}\,,\label{eq:ATldef}\\
A_\phi^C&=\frac{1}{d\Gamma/dq^2}\int_{-1}^{1}\!d\cos\theta_\ell\Big[\int_0^1-\int_{-1}^0\Big]d\cos\theta_{D_1}\Big[\int_0^1-\int_{-1}^0\Big]d\cos\theta_{\Dst}\nonumber\\
&\qquad\times\int_0^{2\pi}\!d\chi\Big[\int_0^{\pi/2}-\int_{\pi/2}^{3\pi/2}+\int_{3\pi/2}^{2\pi}\Big]d\phi_D\,\frac{d^6\Gamma}{dq^2\,d\Omega}\,,\label{eq:APhiCdef}\\
A_\phi^T&=\frac{1}{d\Gamma/dq^2}\int_{-1}^{1}\!d\cos\theta_\ell\int_{-1}^{1}\!d\cos\theta_{D_1}\Big[\int_0^1-\int_{-1}^0\Big]d\cos\theta_{\Dst}\nonumber\\
&\qquad\times\int_0^{2\pi}\!d\chi\Big[\int_0^{\pi}-\int_{\pi}^{2\pi}\Big]d\phi_D\,\frac{d^6\Gamma}{dq^2\,d\Omega}\,.\label{eq:APhiTdef}
\end{align}

Using Eq.~\eqref{eq:d6G} and Appendix~\ref{app:I}, we obtain
\begin{align}
A_C&=\frac{3\,(2I_{22}+I_{23})}{h^2\mathcal H}
=\frac34\alpha_{D_1}\frac{{\rm Re}(H_+H_0^*)-{\rm Re}(H_-H_0^*)\!-\!2\kappa\big[{\rm Re}(H_+H_t^*)+{\rm Re}(H_-H_t^*)\big]}{\mathcal H}\,,\label{eq:AC}\\
A_T&=\frac{3\,(2I_{26}+I_{27})}{h^2\mathcal H}
=\frac34\,\alpha_{D_1}\frac{{\rm Im}(H_+H_0^*)+{\rm Im}(H_-H_0^*)\!-\!2\kappa\big[{\rm Im}(H_+H_t^*)\!-\!{\rm Im}(H_-H_t^*)\big]}{\mathcal H}\,,\label{eq:AT}\\
A_C^{\ell}&=\frac{8\,(2I_{24}+I_{25})}{\pi\,h^2\mathcal H}
=-\frac{1}{\pi}\,\alpha_{D_1}\,\frac{(1-2\kappa)\big[{\rm Re}(H_+H_0^*)+{\rm Re}(H_-H_0^*)\big]}{\mathcal H}\,,\label{eq:ACl}\\
A_T^{\ell}&=\frac{8\,(2I_{28}+I_{29})}{\pi\,h^2\mathcal H}
=-\frac{1}{\pi}\,\alpha_{D_1}\,\frac{(1-2\kappa)\big[{\rm Im}(H_+H_0^*)-{\rm Im}(H_-H_0^*)\big]}{\mathcal H}\,,\label{eq:ATl}\\
A_\phi^C&=\frac{8\,(3I_{13}-I_{14})}{\pi\,h^2\mathcal H}
=-\frac{2}{\pi}\,\frac{{\rm Re}(h_0h_1^*)}{h^2}\,\big(3F_L^{D_1}-1\big)\,,\label{eq:APhiC}\\
A_\phi^T&=\frac{3\,(3I_{16}-I_{17})}{h^2\mathcal H}
=\frac32\,(1+\kappa)\,\frac{{\rm Im}(h_0h_1^*)}{h^2}\,\frac{|H_+|^2-|H_-|^2}{\mathcal H}\,.\label{eq:APhiT}
\end{align}

The asymmetries $A_C$ and $A_C^\ell$ probe the interference of the transverse and longitudinal $W^*$ amplitudes. For $\kappa=0$, they determine ${\rm Re}(H_+H_0^*)$ and ${\rm Re}(H_-H_0^*)$ separately. $A_T$ and $A_T^\ell$ are their counterparts with ${\rm Im}(H_\pm H_0^*)$. They are $\hat T$-odd and $CP$-odd: in the absence of strong phases in the $H_\lambda$, a non-zero value signals $CP$ violation, see Section~\ref{sec:CP}. The asymmetries $A_\phi^C$ and $A_\phi^T$ involve only the $\theta_{D_1}$, $\theta_{\Dst}$ and $\phi_D$ angles, and probe the cosine and sine of the relative strong phase $\delta$, respectively. Together with $|h_0/h_1|$ from the $\theta_{\Dst}$ distribution, they determine the complex ratio $h_0/h_1$ in the semileptonic decay itself. In the SM, $A_\phi^T$ is enhanced by $|H_-|\gg|H_+|$, which makes it a sensitive probe of the strong phase. The asymmetries $A_C,\,A_T,\,A_C^\ell$ and $A_T^\ell$ change sign if $\chi$ is measured towards the $\bar{\nu}_\ell$ (i.e., $\chi\to\chi+\pi$; see Section~\ref{sec:theory}), while $S_3^{D_1}$ and $S_9^{D_1}$ do not.

\subsection{$CP$ Properties}
\label{sec:CP}

The $I$ functions of Appendix~\ref{app:I} hold for complex $H_\lambda$, so in this section we discuss the $CP$ properties in general. For the $CP$-conjugate decay $B\to\bar D_1(\to\bar D^*(\to\bar D\pi)\pi)\ell^+\nu_\ell$, we define the angles as in Section~\ref{sec:theory}, with every particle replaced by its antiparticle; in particular, $\theta_\ell$ is the polar angle of the $\ell^+$. The azimuthal angles are considered in the mirrored sense,
\begin{equation}
\bar\chi\equiv-\chi\,,\qquad\bar\phi_D\equiv-\phi_D\,,
\label{eq:CPconv}
\end{equation}
where $\chi$ and $\phi_D$ are constructed for the $B$ mode exactly as in Section~\ref{sec:theory}. Since $CP$ reverses all momenta, it leaves the polar angles invariant, while it changes the sign of the azimuthal angles, which are fixed by triple products of momenta. With the convention of Eq.~\eqref{eq:CPconv}, the $CP$ image of a $\bar B$ decay is therefore described by the same five angles as the $\bar B$ decay itself.

Note that as the strong interaction conserves $CP$, $h_0$ and $h_1$, including their relative strong phase, are the same for both modes. The $H_\lambda$ carry no strong phase, since the $\bar B\to\Done$ form factors are real, and their weak phases are conjugated. The distribution of the $B$ mode is thus given by Eq.~\eqref{eq:d6G} with $I_k\to\bar I_k$, where
\begin{equation}
\bar I_k=\varepsilon_k\,I_k\,,
\label{eq:CPtrafo}
\end{equation}
with $\varepsilon_k=-1$ for the 22 functions proportional to ${\rm Im}(H_iH_j^*)$, and $\varepsilon_k=+1$ otherwise. Each $I_k$ contains either only ${\rm Re}(H_iH_j^*)$ and $|H_i|^2$, or only ${\rm Im}(H_iH_j^*)$, so that $\varepsilon_k$ is well defined. We further call the 25 structures proportional to $\sin(M\chi+b\,\phi_D)$ $\hat T$-odd, since they change sign under the naive time reversal $\hat T$, which reverses momenta and spins without interchanging initial and final states. The resulting classification is given in Table~\ref{tab:CPclasses}. Note that the relations \eqref{eq:rel} never connect different classes.

\begin{table}[t]
\centering
\renewcommand{\arraystretch}{1.1}
\small
\begin{tabular}{lp{7.3cm}ccl}
\toprule
Class & $I$ functions & Total & Independent & Non-zero with\\
\midrule
$\hat T$-even, $CP$-even & $I_{1}$--$I_{15}$, $I_{19}$--$I_{25}$, $I_{30}$, $I_{32}$, $I_{38}$, $I_{40}$, $I_{46}$, $I_{47}$, $I_{50}$, $I_{51}$, $I_{54}$, $I_{55}$, $I_{58}$, $I_{60}$, $I_{62}$, $I_{64}$ & 36 & 24 & --\\
$\hat T$-odd, $CP$-even & $I_{16}$--$I_{18}$, $I_{35}$, $I_{37}$, $I_{43}$, $I_{45}$ & 7 & 5 & $\delta$\\
$\hat T$-odd, $CP$-odd & $I_{26}$--$I_{29}$, $I_{34}$, $I_{36}$, $I_{42}$, $I_{44}$, $I_{48}$, $I_{49}$, $I_{52}$, $I_{53}$, $I_{56}$, $I_{57}$, $I_{59}$, $I_{61}$, $I_{63}$, $I_{65}$ & 18 & 9 & $\phi_{\rm w}$\\
$\hat T$-even, $CP$-odd & $I_{31}$, $I_{33}$, $I_{39}$, $I_{41}$ & 4 & 2 & $\delta$ and $\phi_{\rm w}$\\
\midrule
Total & & 65 & 40 & \\
\bottomrule
\end{tabular}
\caption{Classification of the $I$ functions under $\hat T$ and $CP$, for the convention of Eq.~\eqref{eq:CPconv}. The column ``Independent'' gives the number of linearly independent combinations after imposing Eq.~\eqref{eq:rel}. The last column lists the phases required for a non-zero value: the strong phase $\delta$ of $h_0/h_1$ and/or a weak phase $\phi_{\rm w}$ between the $H_\lambda$.}
\label{tab:CPclasses}
\end{table}

In each $q^2$ bin, we define the $CP$-averaged coefficients and the $CP$ asymmetries
\begin{equation}
S_k=\frac{P(q^2)(I_k+\bar I_k)}{d(\Gamma+\bar\Gamma)/dq^2}\,,\qquad
A_k=\frac{P(q^2)(I_k-\bar I_k)}{d(\Gamma+\bar\Gamma)/dq^2}\,.
\label{eq:SkAk}
\end{equation}
where the normalization factor is $
P(q^2)=27\mathcal N(q^2)\mathcal B_{D_1D^*}/(
32\pi^2 h^2)$.
By Eq.~\eqref{eq:CPtrafo}, $A_k$ vanishes for the 43 $CP$-even functions and $S_k$ 
vanishes for the 22 $CP$-odd ones, leaving 29 independent $CP$-averaged observables and 11 independent $CP$ asymmetries. Since $I_1$--$I_{12}$ are $CP$-even, $d\Gamma/dq^2$ and the distributions in $\theta_\ell$, $\theta_{D_1}$ and $\theta_{\Dst}$ are $CP$-symmetric, and $CP$ violation can only appear in the azimuthal structure. Equation~\eqref{eq:CPtrafo} relies on the absence of strong phases in the $H_\lambda$. Interference with other $\Dst\pi$ states could induce such phases, in which case the $CP$-odd $I_k$ could be non-zero in each mode without $CP$ violation, whereas the asymmetries $A_k$, which compare the $\bar B$ and $B$ modes, remain unambiguous signals of $CP$ violation.

In the SM, the $H_\lambda$ are relatively real and hence all 22 $CP$-odd functions vanish, and the $A_k$ are null tests. Non-zero values require a weak phase between the $H_\lambda$, e.g., from an NP operator with a complex coefficient.

Also note that a non-vanishing $\hat T$-odd observable is not by itself a signal of $CP$ violation. In the SM, the seven $\hat T$-odd $CP$-even functions are proportional to
\begin{equation}
{\rm Im}(h_0h_1^*)=\frac{1}{\sqrt2}\,{\rm Im}(A_SA_D^*)\,,
\label{eq:ImSD}
\end{equation}
where we used Eq.~\eqref{eq:SD}. They vanish for a pure $D$ (or pure $S$) wave and arise only from the interference of the $S$-wave admixture, of $\mathcal O(\Lambda_{\rm QCD}/m_c)$, with the dominant $D$ wave, provided the two have a relative strong phase. These functions take the same values in the $\bar B$ and $B$ modes, and thus measure the $S$--$D$ phase of $\Done\to\Dst\pi$. Additional strong phases, depending on the $\Dst\pi$ invariant mass, can arise from interference with the $D_1'$ or non-resonant $\Dst\pi$ production.

\section{Numerical Results for observables}

\label{sec:results}

In this section, we present the SM predictions for the observables defined in Section~\ref{sec:obs}.
First, we specify the inputs and then discuss the differential distribution in $q^2$, the
branching fractions, the $\Done$ polarization, the forward--backward asymmetry, the longitudinal polarization fraction of the lepton pair, and finally the angular asymmetries. We show the \(q^2\) dependence of these observables over the entire kinematic range for both muon and tau final states.

The most crucial inputs for the estimates of observables for this charged-current semileptonic decay are the $\bar B \to \Done$ form factors for which we use the LCSR predictions from Ref.~\cite{Gubernari:2022hrq}. In the SM, the hadronic matrix element is parametrized in terms of four form factors $A(q^2), V_0(q^2), V_1(q^2)$ and $V_2(q^2)$ which are extrapolated from the space-like to the physical region via the parametrization given in Eq.~\eqref{eq:zpar}. 
In order to disentangle the two $1^+$ states, the LCSR analysis of Ref.~\cite{Gubernari:2022hrq} leads to two solutions for the parameters $F(0)$ and $\beta_F$, given in Table~4 of that work, which we refer to as solution-1 (Sol-1) and solution-2 (Sol-2). As both the solutions are valid, we show our results for observables considering both of them. We find that the two solutions differ in the relative size of the helicity amplitudes of Eq.~\eqref{eq:HD1}. The longitudinal amplitude $H_0$ dominates the rate in Sol-1, whereas the transverse amplitude $H_-$ dominates in Sol-2.  In the
following, we find that several observables, such as $F_L^{D_1}$ and $A_\phi^C$, take clearly
different values for the two solutions. A measurement of these observables can therefore test which of the two solutions is preferred.

The meson masses, the lepton masses, the $B^-$ lifetime and the CKM element are
taken from Ref.~\cite{ParticleDataGroup:2024cfk}: $m_B=5.279$~GeV, $m_{D_1}=2.422$~GeV,
$m_D=1.865$~GeV, $m_\mu=0.106$~GeV, $m_\tau=1.777$~GeV,
$\tau_{B^-}=1.638$~ps and $|V_{cb}|=0.041$. The value of $|V_{cb}|$ enters only
the branching fractions in Table~\ref{tab:BRres} and the  differential distribution in $q^2$ in
Fig.~\ref{fig:q2obs}. The other observables are ratios, and hence do not depend on
$|V_{cb}|$ or on the branching fractions of the two strong decays. The entire kinematic
range is $m_\ell^2\leq q^2\leq(m_B-m_{D_1})^2\simeq8.2~{\rm GeV}^2$. The uncertainties of our results are dominated by those of the form-factor parameters, and we neglect all other parametric uncertainties.

\subsection{\texorpdfstring{Predictions for differential distribution and observables from uni-angular distributions}{Distributions in q2 and the angles}}
\label{sec:resuni}

\begin{figure}[p]
\centering
\includegraphics[width=0.42\textwidth]{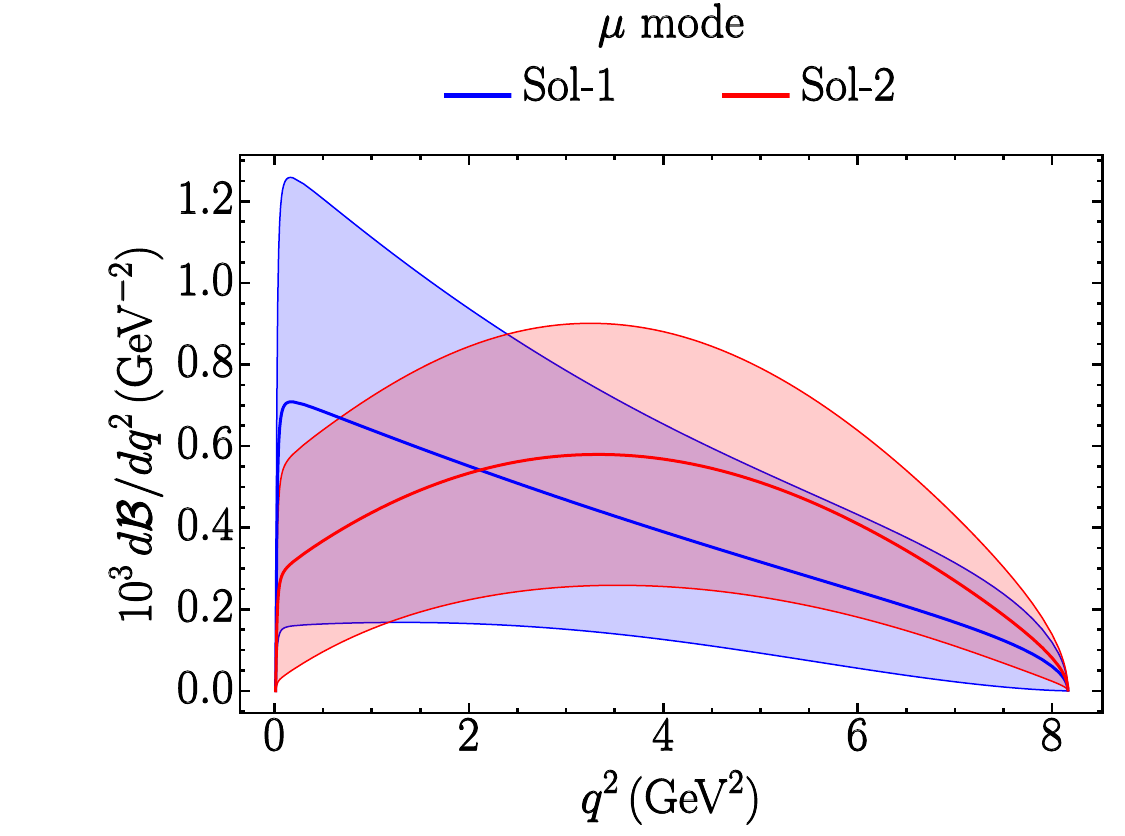}\hspace{0.03\textwidth}
\includegraphics[width=0.42\textwidth]{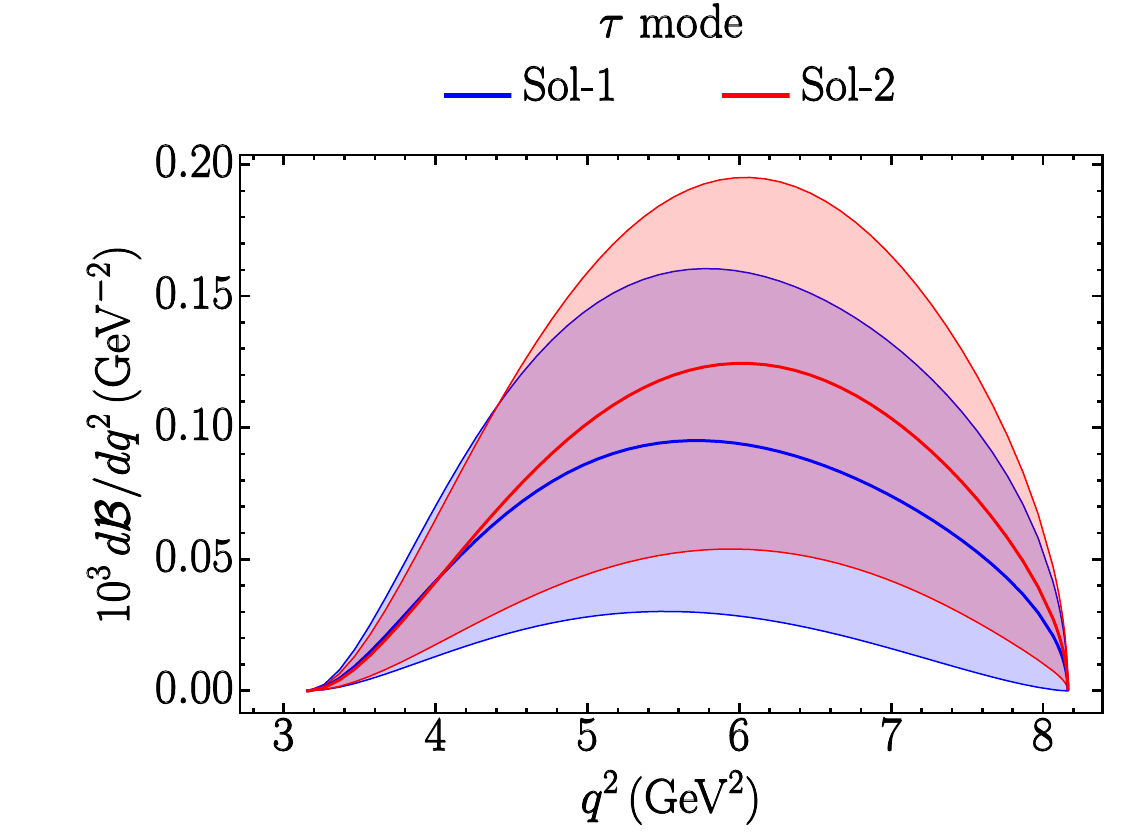}\\[2pt]
\includegraphics[width=0.42\textwidth]{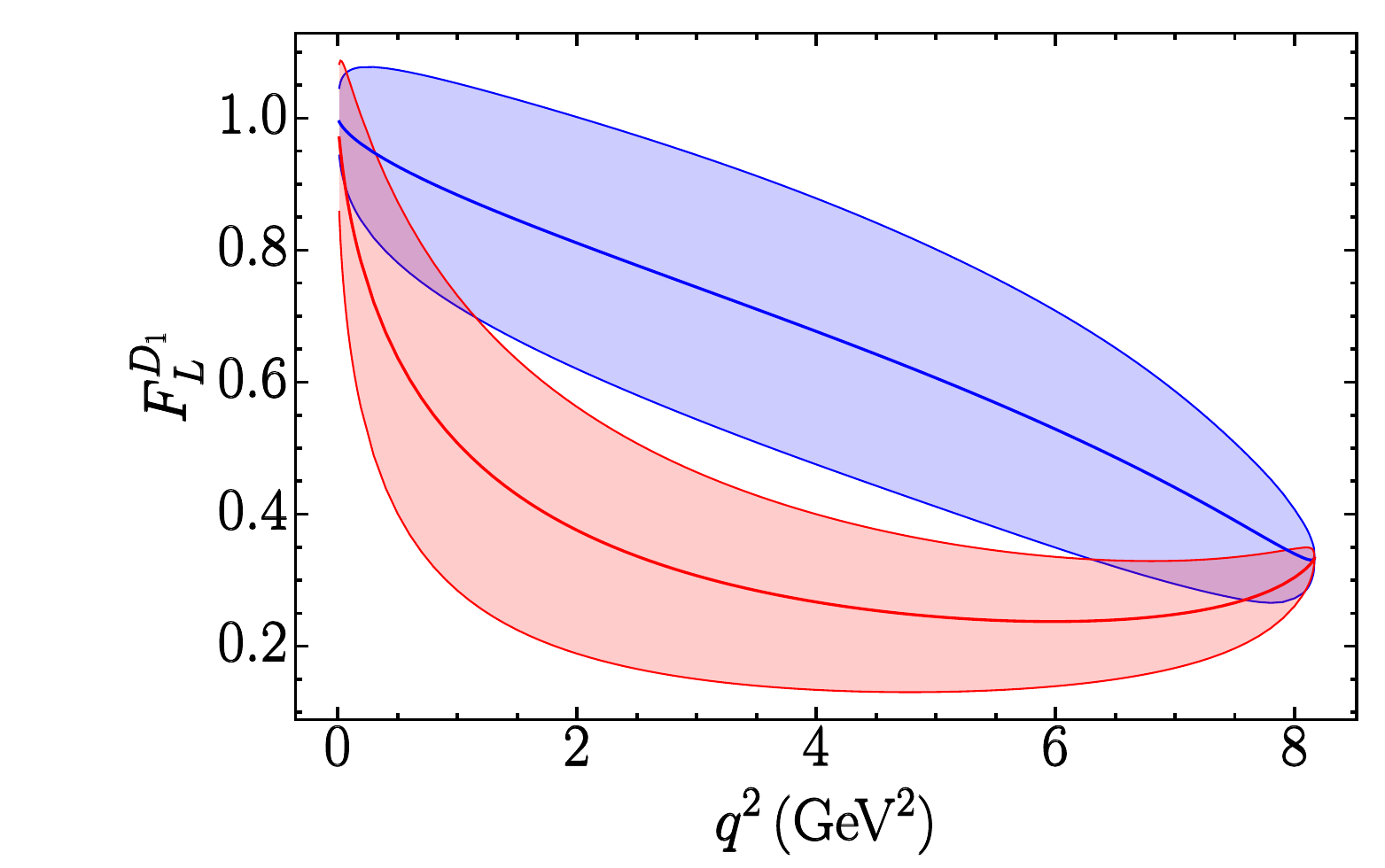}\hspace{0.03\textwidth}
\includegraphics[width=0.42\textwidth]{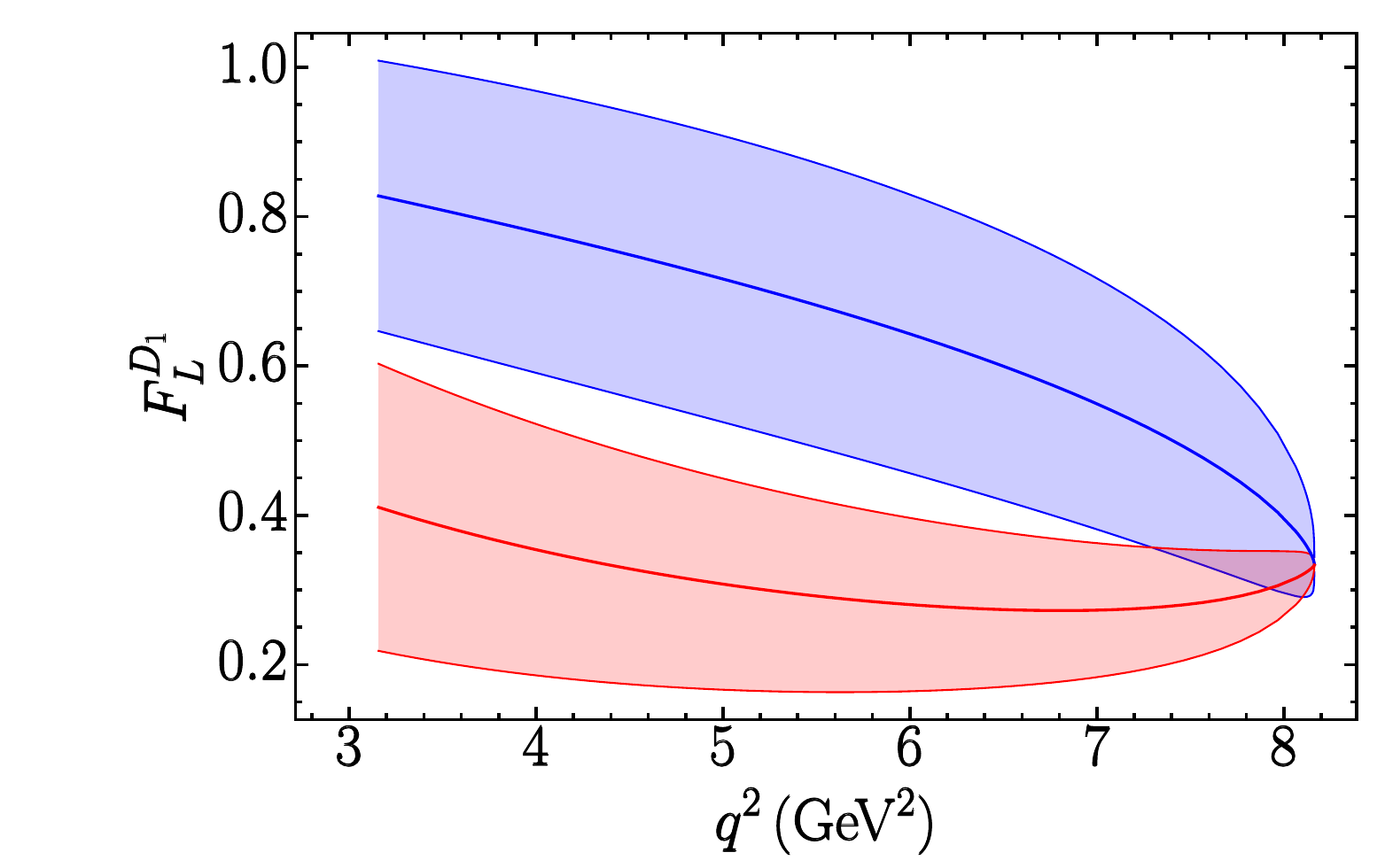}\\[2pt]
\includegraphics[width=0.42\textwidth]{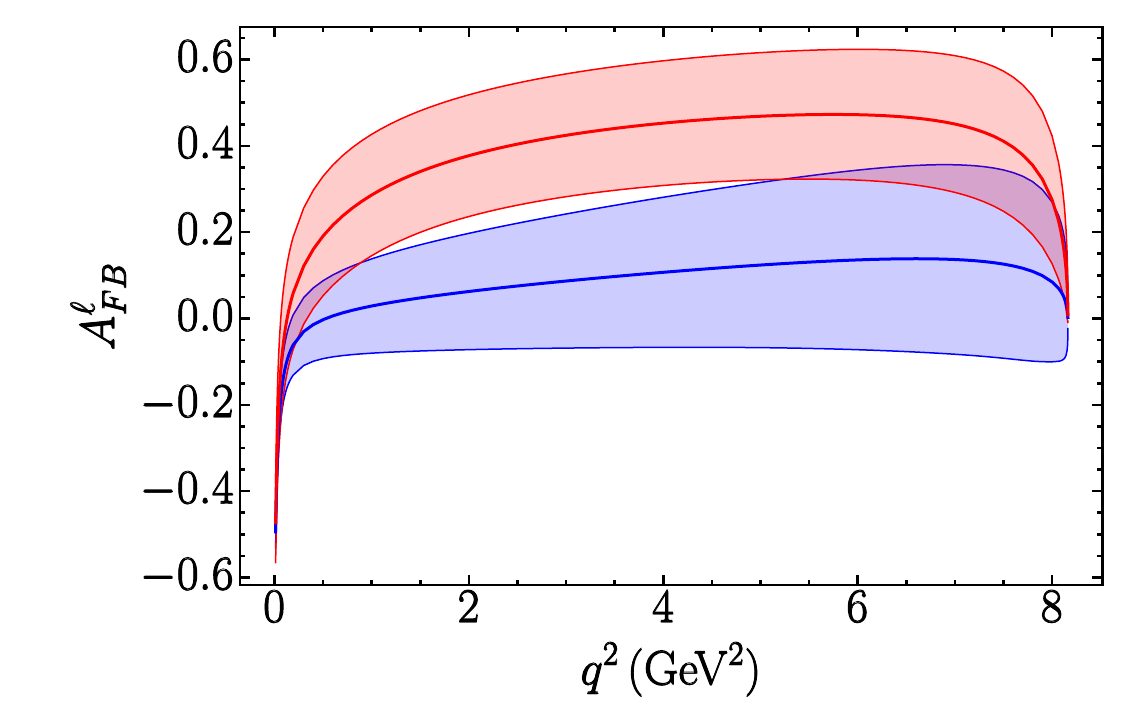}\hspace{0.03\textwidth}
\includegraphics[width=0.42\textwidth]{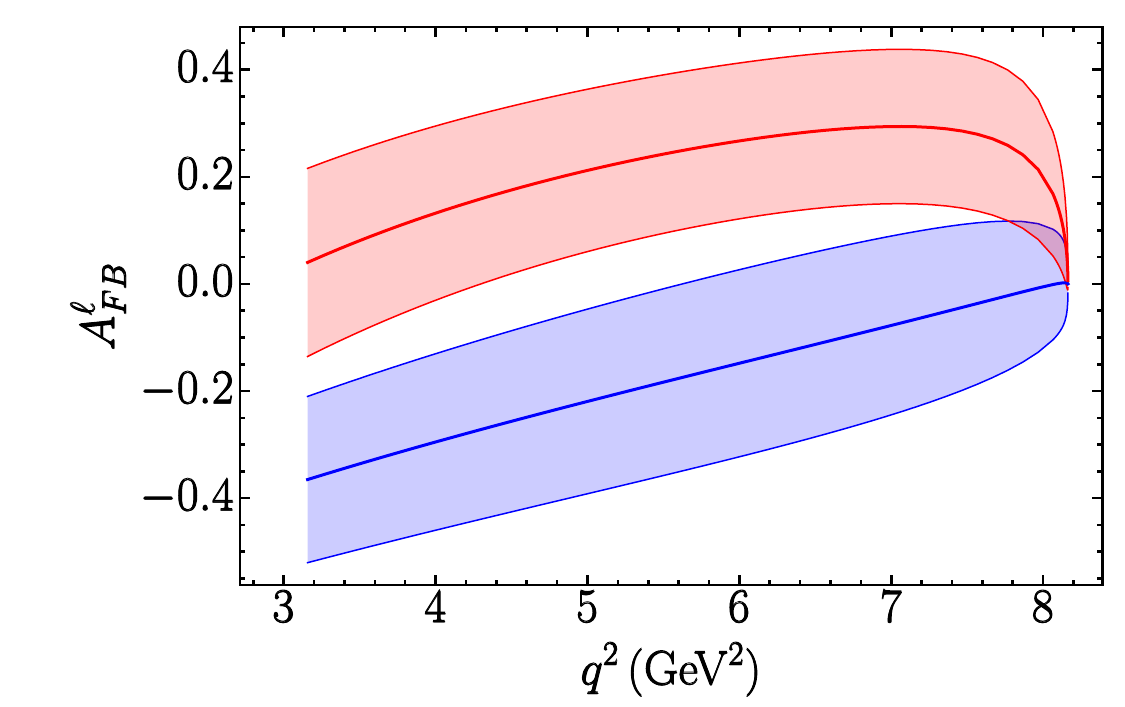}\\[2pt]
\includegraphics[width=0.42\textwidth]{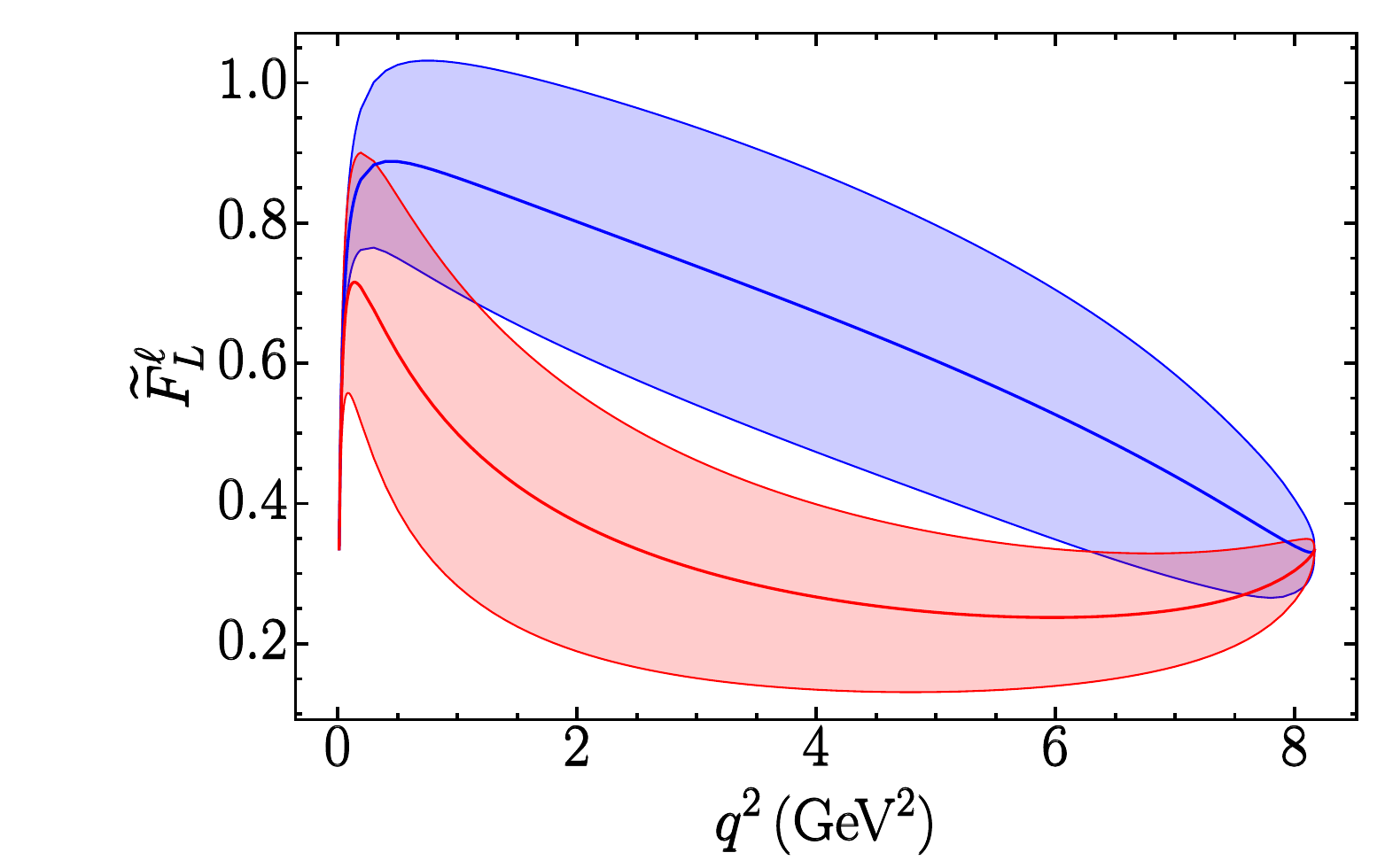}\hspace{0.03\textwidth}
\includegraphics[width=0.42\textwidth]{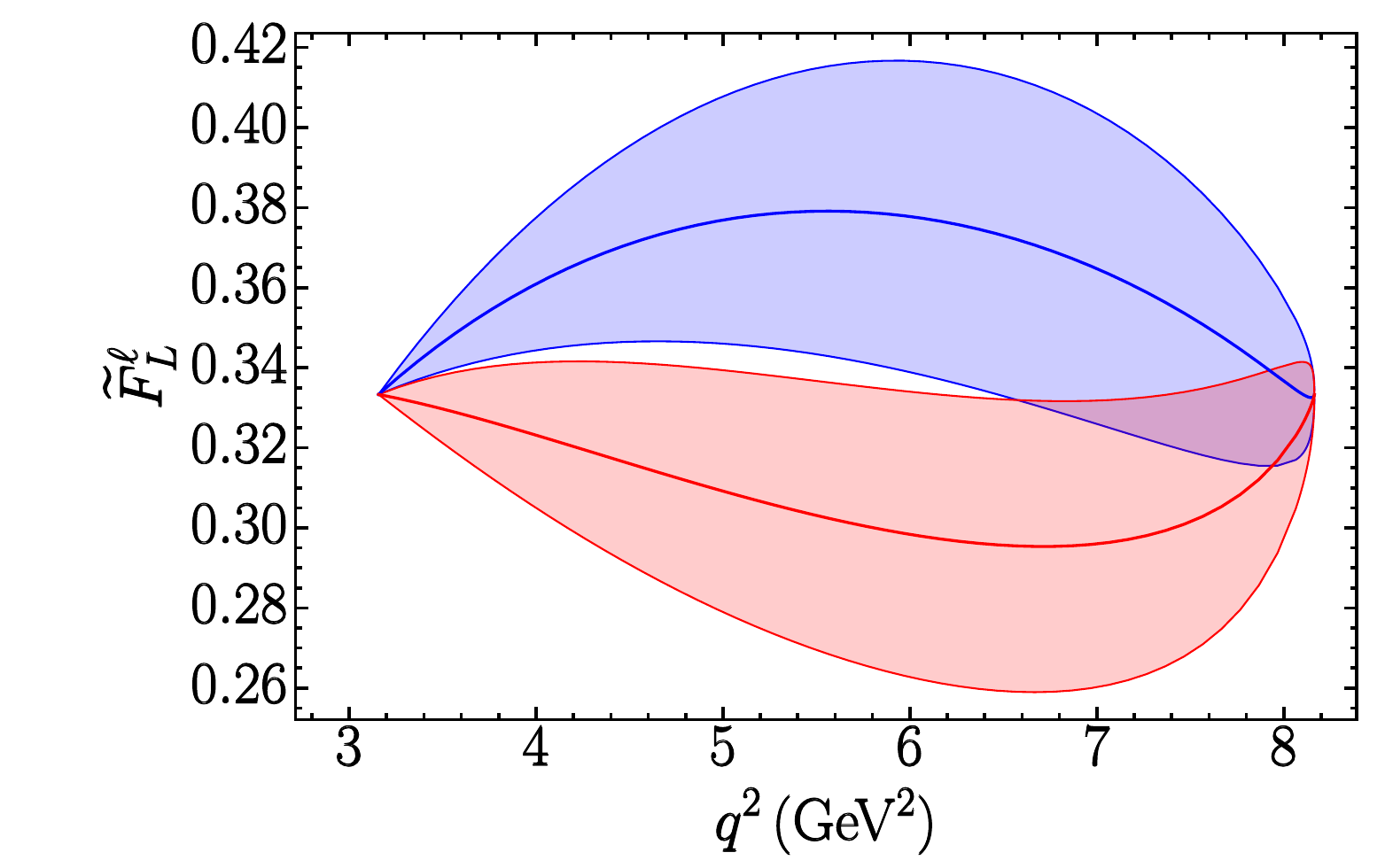}
\caption{Differential distribution in $q^2$ (first row), longitudinal polarization fraction $F_L^{D_1}$ (second row), forward--backward asymmetry $A_{FB}^\ell$ (third row) and longitudinal polarization fraction of the lepton $\widetilde F_L^{\ell}$ (fourth row) of $\bar B\to\Done(\to\Dst(\to D\pi)\pi)\ell^-\bar{\nu}_\ell$ in the SM, as functions of $q^2$, for $\ell=\mu$ (left) and $\ell=\tau$ (right). We use the LCSR form factors of Ref.~\cite{Gubernari:2022hrq}; Sol‑1 is shown in blue and Sol‑2 in red. The bands depict the $\pm 1 \sigma$ uncertainty arising from the $\bar B \to \Done$ form factors. }
\label{fig:q2obs}
\end{figure}

The full decay depends on the six variables $q^2$, $\cos\theta_\ell$, $\cos\theta_{D_1}$, $\cos\theta_{\Dst}$, $\chi$ and $\phi_D$. Each distribution is obtained by integrating Eq.~\eqref{eq:d6G} over the other five variables. The differential distribution in $q^2$, $F_L^{D_1}$, $A_{FB}^\ell$ and $\widetilde F_L^{\ell}$ are shown in Fig.~\ref{fig:q2obs}.

\paragraph*{ $d\mathcal B/dq^2$ distributions:}

The differential distribution in $q^2$ is shown in the top row of Fig.~\ref{fig:q2obs}.
For $\ell=\mu$, the distribution of Sol-1 is largest at low $q^2$, since $H_0$ is enhanced by $1/\sqrt{q^2}$ there. The distribution of Sol-2 peaks at intermediate $q^2$, where $H_-$ gives the largest contribution. In both solutions, the rate vanishes at the endpoint $q^2=(m_B-m_{D_1})^2$, where $|\vec p_{D_1}|\to0$.  For $\ell=\tau$, the phase space starts at $q^2=m_\tau^2$, and the two solutions are closer to each other. 

Integrating Eq.~\eqref{eq:dGdq2} over $q^2$, we obtain the branching fractions of the full five-body decay $\bar B\to\Done(\to\Dst(\to D\pi)\pi)\ell^-\bar{\nu}_\ell$. The results for $\ell=\mu$ and $\ell=\tau$ are given in Table~\ref{tab:BRres} for both solutions of the LCSR form factors. We can see that the uncertainties are large as the form-factor parameters are not precisely known.

\begin{table}[t]
\centering
\renewcommand{\arraystretch}{1.3}
\begin{tabular}{lccc}
\toprule
 & \multicolumn{2}{c}{$\mathcal B(\bar B\to\Done(\to\Dst(\to D\pi)\pi)\ell^-\bar{\nu}_\ell)$ [\%]} & \\
\cmidrule(lr){2-3}
 & $\ell=\mu$ & $\ell=\tau$ & $R(D_1)$\\
\midrule
LCSR Sol-1\hspace{0.5cm} & $0.316\pm0.213$ & $0.0318\pm0.0222$ & $0.102\pm0.024$\\
LCSR Sol-2\hspace{0.5cm} & $0.352\pm0.202$ & $0.0400\pm0.0231$ & $0.114\pm0.011$\\
\bottomrule
\end{tabular}
\caption{SM branching fractions of the full  $\bar B\to\Done(\to\Dst(\to D\pi)\pi)\ell^-\bar{\nu}_\ell$ and the ratio $R(D_1)$ of Eq.~\eqref{eq:RD1}, for the two solutions of the LCSR form factors~\cite{Gubernari:2022hrq}. We use $\mathcal B(\Done^0\to{\Dst}^{+}{\pi}^{-})=2/3$ and $\mathcal B(D^{*+}\to D^0\pi^+)=0.677$~\cite{ParticleDataGroup:2024cfk}. The $\pm 1 \sigma$ uncertainty arises from the $\bar B \to \Done$ form factors. }
\label{tab:BRres}
\end{table}

In order to reduce the dependence on the form factors, we also consider the ratio
\begin{equation}
R(D_1)=\frac{\mathcal B(\bar B\to\Done(\to\Dst(\to D\pi)\pi)\tau^-\bar{\nu}_\tau)}{\mathcal B(\bar B\to\Done(\to\Dst(\to D\pi)\pi)\mu^-\bar{\nu}_\mu)}\,,
\label{eq:RD1}
\end{equation}
where both branching fractions are evaluated with the same form-factor parameters. Therefore, a large part of the form-factor uncertainty cancels in this ratio. The factor $\mathcal B_{D_1D^*}$ also cancels, and $R(D_1)$ depends on the $\bar B\to\Done\ell^-\bar{\nu}_\ell$ part.  As we can see from Table~\ref{tab:BRres}, both solutions agree with $R(D_1)=0.10\pm0.02$ obtained in Ref.~\cite{Gubernari:2022hrq}. Thus, $R(D_1)$ provides a cleaner test of lepton flavor universality than the branching fractions, complementary to $R(D)$ and $R(D^*)$.

\begin{table}[t]
\centering
\begin{tabular}{lcccccc}
\toprule
 & \multicolumn{2}{c}{$\langle A_{FB}^\ell\rangle$} & \multicolumn{2}{c}{$\langle F_L^{D_1}\rangle$} & \multicolumn{2}{c}{$\langle\widetilde F_L^{\ell}\rangle$}\\
\cmidrule(lr){2-3}\cmidrule(lr){4-5}\cmidrule(lr){6-7}
 & $\ell=\mu$ & $\ell=\tau$ & $\ell=\mu$ & $\ell=\tau$ & $\ell=\mu$ & $\ell=\tau$\\
\midrule
LCSR Sol-1 & $0.068\pm0.141$ & $-0.166\pm0.169$ & $0.742\pm0.190$ & $0.648\pm0.185$ & $0.723\pm0.182$ & $0.370\pm0.031$\\
LCSR Sol-2 & $0.399\pm0.142$ & $0.242\pm0.144$ & $0.335\pm0.154$ & $0.294\pm0.116$ & $0.330\pm0.150$ & $0.304\pm0.031$\\
\bottomrule
\end{tabular}
\caption{The SM predictions for the $q^2$-integrated forward--backward asymmetry, longitudinal polarization fraction of $\Done$  and longitudinal polarization fraction of the lepton pair of $\bar B\to\Done(\to\Dst(\to D\pi)\pi)\ell^-\bar{\nu}_\ell$, for the two solutions of the LCSR form factors~\cite{Gubernari:2022hrq} considering the $\pm 1 \sigma$ uncertainties obtained from form-factor parameters.}
\label{tab:D1int}
\end{table}

\paragraph*{$F_L^{D_1}$ and $A_{FB}^\ell$ :}

Next, we discuss the longitudinal polarization fraction of the $\Done$ and the forward--backward asymmetry of the charged lepton, shown in the second and third rows of Fig.~\ref{fig:q2obs}, respectively. The $q^2$-integrated values of $F_L^{D_1}$ and $A_{FB}^\ell$ are presented in Table~\ref{tab:D1int}. For $\ell=\mu$, at low $q^2$, $F_L^{D_1}$ is close to $1$ in both solutions. As in the $q^2$-distribution, this is due to the $1/\sqrt{q^2}$ enhancement of $H_0$. At larger $q^2$, the two solutions behave differently. In Sol-1, $F_L^{D_1}$ decreases slowly, and the $\Done$ is mostly longitudinally polarized. In Sol-2, $F_L^{D_1}$ falls quickly to about $0.4$ at $q^2\simeq2~{\rm GeV}^2$, and reaches a shallow minimum of about $0.24$ near $q^2\simeq6~{\rm GeV}^2$.  We find that the bands of the two solutions do not overlap for
$1\lesssim q^2\lesssim6~{\rm GeV}^2$. A measurement of $F_L^{D_1}$ in this
range can therefore discriminate between the two form-factor solutions.

For $\ell=\tau$, $F_L^{D_1}$ starts at about $0.8$ in Sol-1 and $0.4$ in Sol-2, and the bands are separated up to $q^2\simeq7~{\rm GeV}^2$.
The forward--backward asymmetry behaves in the opposite way. For $\ell=\mu$, $A_{FB}^\ell$ starts at about $-1/2$ at threshold, where the helicity-flip term $-4\kappa\,{\rm Re}(H_0H_t^*)$ in Eq.~\eqref{eq:AFB} is large. It becomes positive already at low $q^2$. Away from the threshold, $A_{FB}^\ell$ stays below about $0.15$ in Sol-1, whereas it reaches about $0.47$ in Sol-2. This is expected, since for $\ell=\mu$ the asymmetry cannot exceed $3\big(1-F_L^{D_1}\big)/4$ away from the threshold, and it reaches this limit when $H_+$ vanishes. A smaller longitudinal fraction therefore allows a larger asymmetry. 
 However, the bands of $A_{FB}^\ell$ are wide and lie close to each other.
Thus, in the muon mode, $F_L^{D_1}$ is the better observable to
distinguish the two solutions.

For $\ell=\tau$, the two solutions differ even in sign. In Sol-1, $A_{FB}^\ell$ starts at about $-0.4$ at threshold, where the helicity-flip term dominates, and rises to zero at the endpoint. In Sol-2, the larger $H_-$ compensates this term, and $A_{FB}^\ell$ is positive and reaches about $0.3$. We find that the bands are separated over most of the $q^2$ range, and the integrated values in Table~\ref{tab:D1int} have opposite signs. 
Thus, for $\ell=\tau$, $A_{FB}^\ell$ can also distinguish the two
solutions.

\paragraph*{$\widetilde F_L^{\ell}$ :}
The longitudinal polarization fraction of the lepton pair, $\widetilde F_L^{\ell}$ of Eq.~\eqref{eq:FLl}, is shown in the bottom row of Fig.~\ref{fig:q2obs}. It is obtained from the $\cos\theta_\ell$ distribution and is independent of the $\Done\to\Dst\pi$ decay. From Eq.~\eqref{eq:FLl}, the deviation $\widetilde F_L^{\ell}-1/3$ is proportional to $(1-2\kappa)\big(2|H_0|^2-|H_+|^2-|H_-|^2\big)$. For $\ell=\mu$, the factor $(1-2\kappa)$ is close to $1$ except near threshold, so that $\widetilde F_L^{\ell}$ follows $F_L^{D_1}$. For $\ell=\tau$,  this factor is within the range $0-0.6$ over the whole $q^2$ range, and $\widetilde F_L^{\ell}$ stays between about $0.30$ and $0.40$ with a small uncertainty. As we can see, the central curve of Sol-1 lies above $1/3$, whereas that of Sol-2 lies below it, and both reach $1/3$ at threshold and at the endpoint. Thus, in the $\tau$ mode, $\widetilde F_L^{\ell}$ separates the two
solutions with a much smaller uncertainty than $F_L^{D_1}$, with
$\langle\widetilde F_L^{\ell}\rangle=0.37\pm0.03$ for Sol-1 and
$0.30\pm0.03$ for Sol-2 (see Table~\ref{tab:D1int}).

\begin{figure}[t]
\centering
\includegraphics[width=0.48\textwidth]{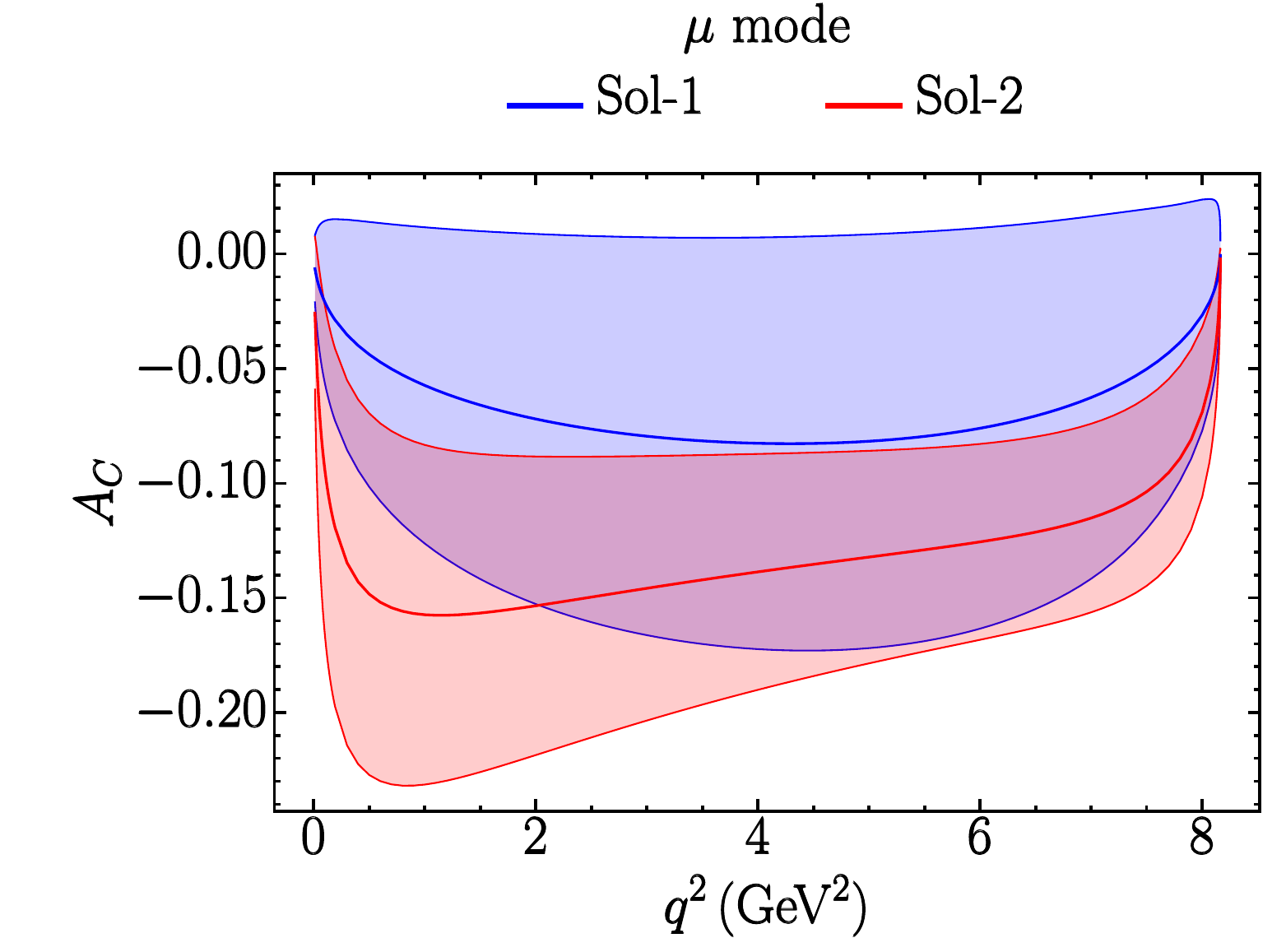}\hfill
\includegraphics[width=0.48\textwidth]{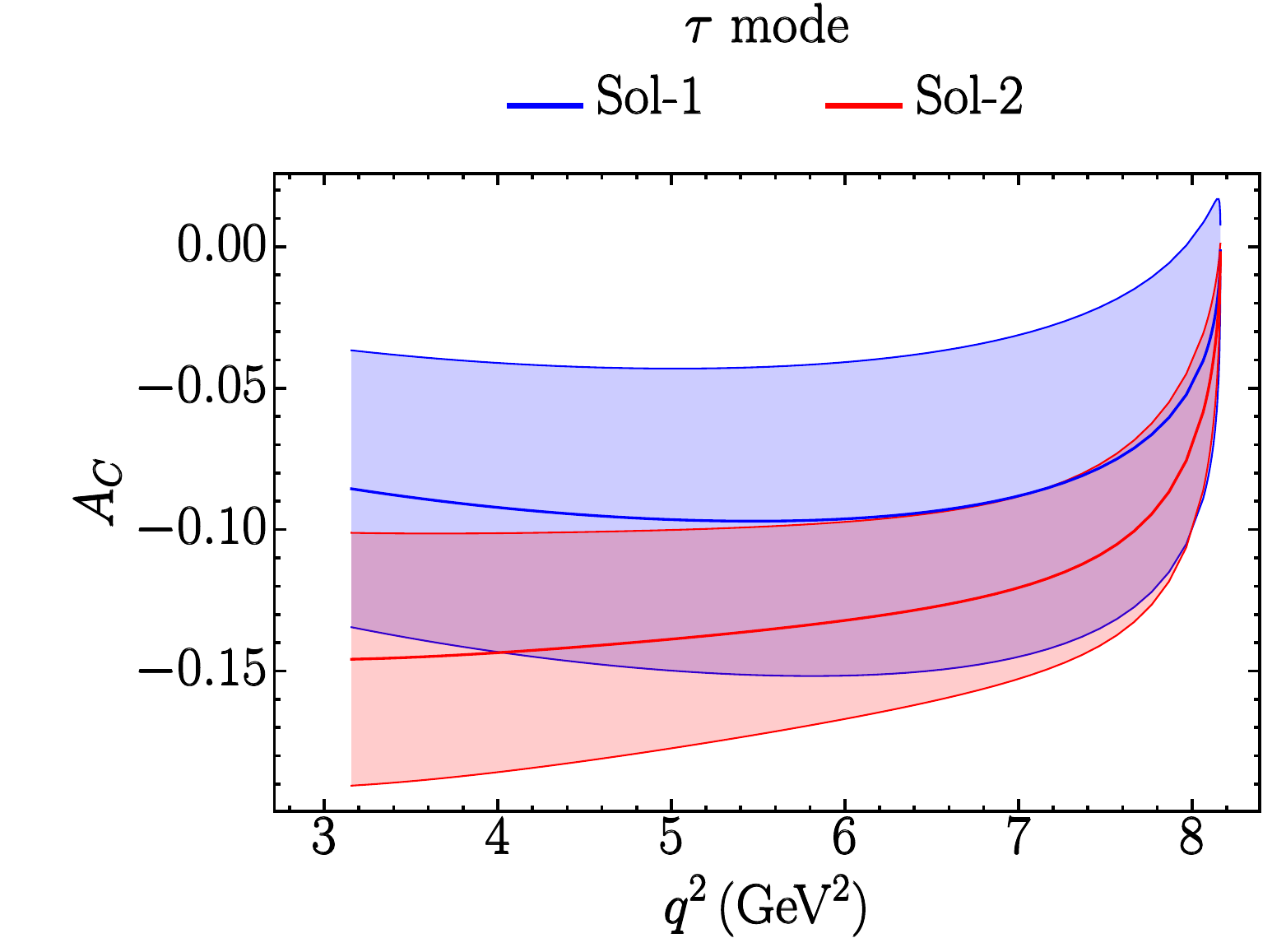}\\[4pt]
\includegraphics[width=0.48\textwidth]{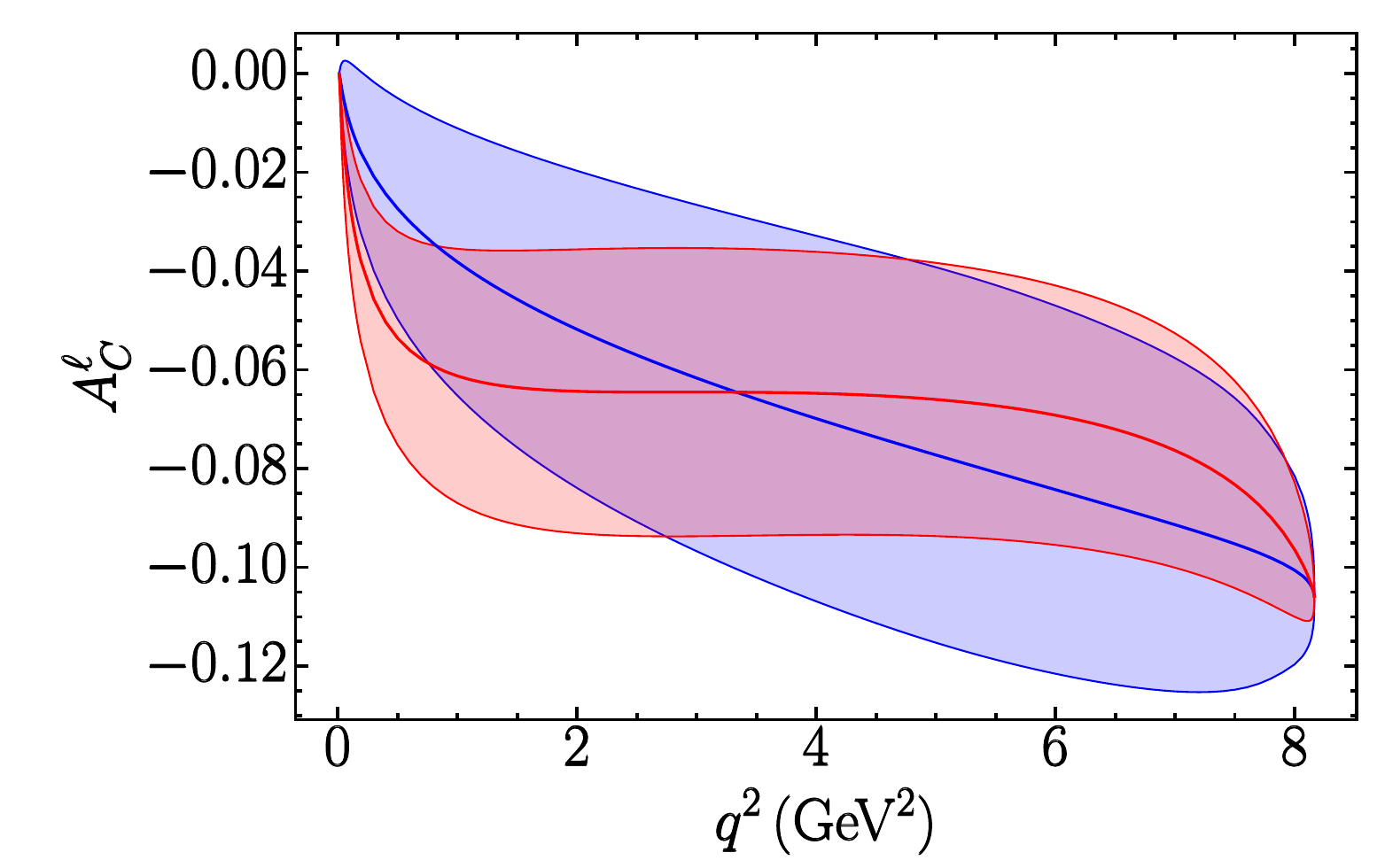}\hfill
\includegraphics[width=0.48\textwidth]{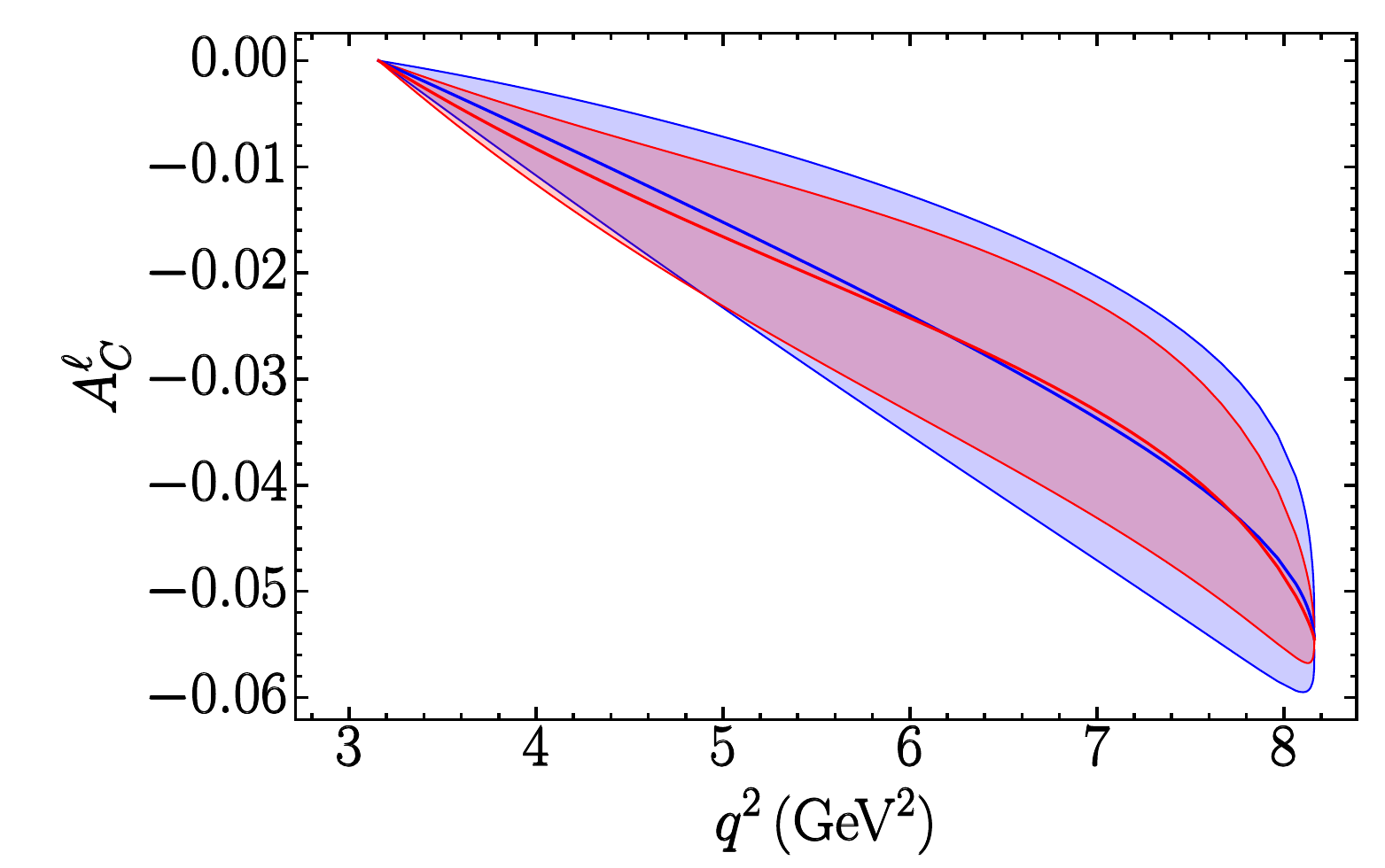}\\[4pt]
\includegraphics[width=0.48\textwidth]{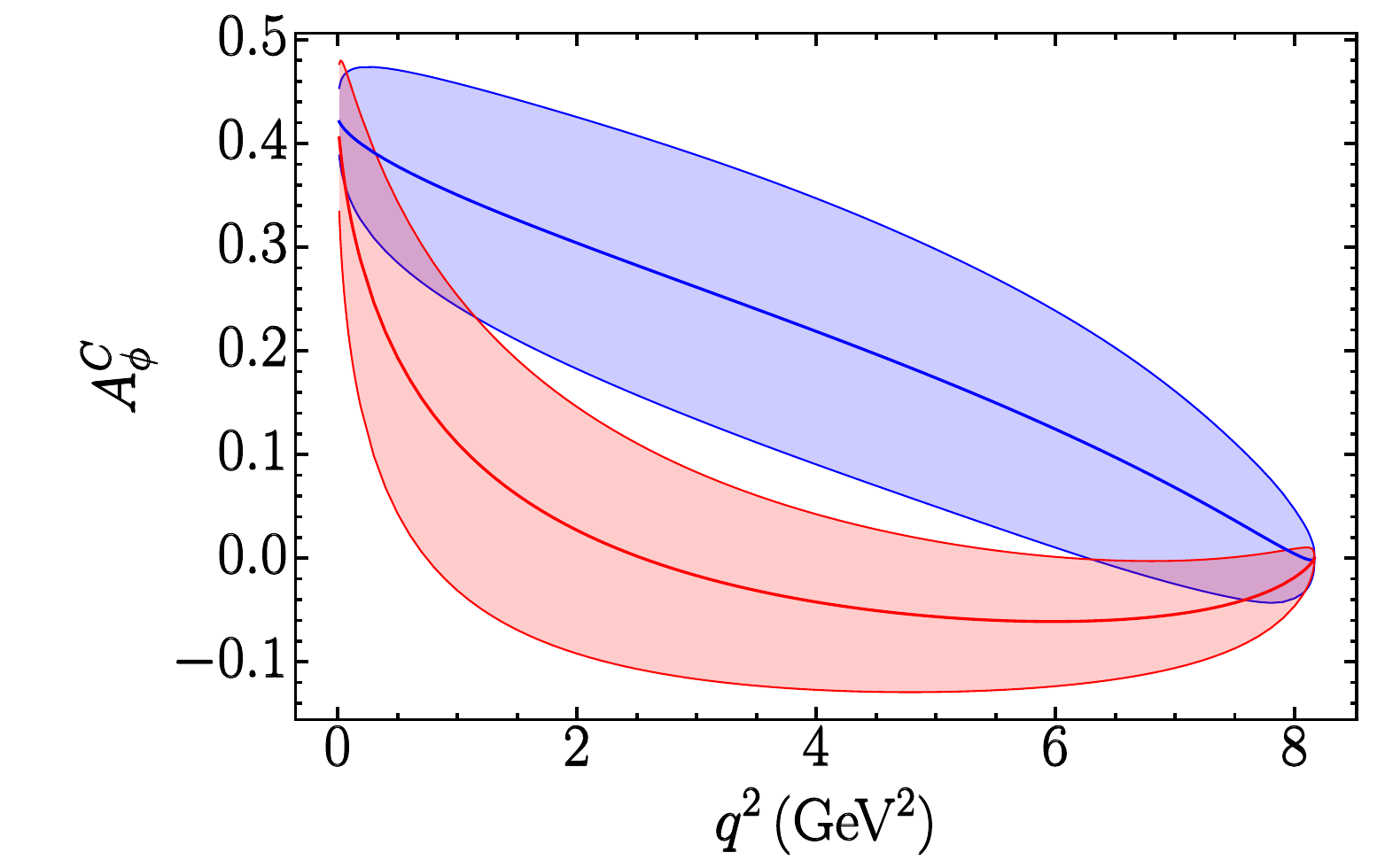}\hfill
\includegraphics[width=0.48\textwidth]{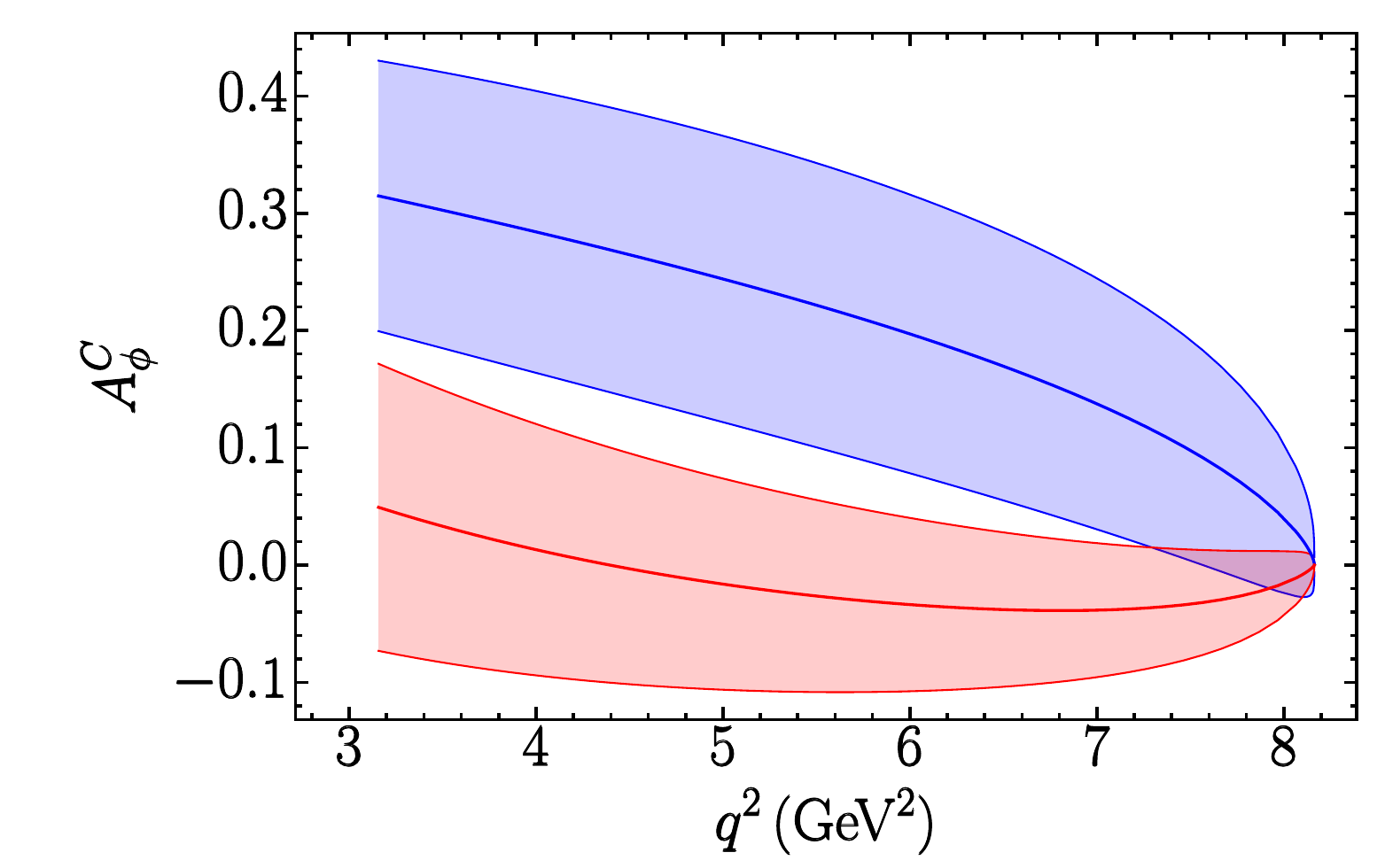}
\caption{Angular asymmetries in the SM, as functions of $q^2$, for $\ell=\mu$ (left) and $\ell=\tau$ (right). From top to bottom, the rows show $A_C$, $A_C^\ell$ and $A_\phi^C$ of Eqs.~\eqref{eq:AC}, \eqref{eq:ACl} and \eqref{eq:APhiC}. We use the LCSR form factors of Ref.~\cite{Gubernari:2022hrq}; Sol‑1 is shown in blue and Sol‑2 in red. The bands depict the $\pm 1 \sigma$ uncertainty arising from the $\bar B \to \Done$ form factors.}
\label{fig:asym}
\end{figure}

\subsection{Predictions for angular asymmetries}
\label{sec:resasym}

As discussed in Section~\ref{sec:asym}, the one-dimensional distributions do not contain the interference of the transverse and longitudinal amplitudes. This interference is probed by the angular asymmetries, which are shown in Fig.~\ref{fig:asym}. In the SM, the helicity amplitudes $H_\lambda$ for $B \to \Done$ are real, and hence several of these asymmetries which are proportional to imaginary parts of the combinations of $H_\lambda$ vanish, providing null tests for the SM. In Fig.~\ref{fig:asym} we show the $q^2$ variation of the non-zero asymmetries only. 

\paragraph*{$A_C$ and $A_C^\ell$ :}
The asymmetries $A_C$ and $A_C^\ell$ are shown in the top and middle rows of Fig.~\ref{fig:asym}. These change sign under \(\chi\to\chi+\pi\), so that their signs depend on the convention for $\chi$ given in Section~\ref{sec:theory}. Both are proportional to $\alpha_{D_1}$, and we find that the central values are negative. For $\ell=\mu$, $A_C$ reaches about $-0.08$ in Sol-1, whereas it reaches about $-0.15$ in Sol-2, where $H_-$ is larger. 
The asymmetry $A_C^\ell$ grows in magnitude with $q^2$ and reaches about $-0.1$
for $\ell=\mu$ and $-0.05$ for $\ell=\tau$ at the endpoint $q^2_{\rm max}$. Since the
bands overlap, the two solutions give indistinguishable results for $A_C$ and $A_C^\ell$.

\paragraph*{$A_\phi^C$ :}
The asymmetry $A_\phi^C$ is shown in the bottom row of Fig.~\ref{fig:asym}. For the pure $D$ wave, it is proportional to $(3F_L^{D_1}-1)$, see Eq.~\eqref{eq:APhiC}. Hence, it starts at about $0.42$ for $\ell=\mu$ and vanishes at $q^2_{\rm max}$, where $F_L^{D_1}=1/3$. In Sol-1, it decreases slowly, whereas in Sol-2 it changes sign at $q^2\simeq2.5~{\rm GeV}^2$. For $\ell=\tau$, it decreases from  $0.3$ to zero in Sol-1, whereas it stays close to zero in Sol-2. We find that the bands are well separated for $1\lesssim q^2\lesssim6~{\rm GeV}^2$ for $\ell=\mu$, and over most of the $q^2$ range for $\ell=\tau$. Thus, like $F_L^{D_1}$, $A_\phi^C$ can distinguish
the two solutions.

As mentioned earlier, the asymmetries $A_T$ and $A_T^\ell$ vanish in the SM, since the $H_\lambda$ are relatively real, and we do not show them. In contrast, $A_\phi^T$ is non-zero in the SM if $\Done\to\Dst\pi$ has a strong phase, see Eq.~\eqref{eq:APhiT}. Using the LHCb mixing parameters as described in Section~\ref{sec:strong}, we obtain the $q^2$-integrated values given in Table~\ref{tab:Toddint}. For Sol-2, $A_\phi^T$ is non-zero at about the $1.6\sigma$ level, whereas for Sol-1 it is compatible with zero.

\begin{table}[t]
\centering
\renewcommand{\arraystretch}{1.3}
\begin{tabular}{lcc}
\toprule
 & \multicolumn{2}{c}{$\langle A_\phi^T\rangle\ [10^{-2}]$}\\
\cmidrule(lr){2-3}
 & $\ell=\mu$ & $\ell=\tau$\\
\midrule
LCSR Sol-1\hspace{0.5cm} & {$-0.212\pm0.406$} & {$-0.251\pm0.443$}\\
LCSR Sol-2\hspace{0.5cm} & {$-1.029\pm0.642$} & {$-1.077\pm0.669$}\\
\bottomrule
\end{tabular}
\caption{Predictions for the $q^2$-integrated asymmetry $A_\phi^T$ of the $\bar B\to\Done(\to\Dst(\to D\pi)\pi)\ell^-\bar{\nu}_\ell$, in units of $10^{-2}$, with ${\rm Im}(h_0h_1^*)/h^2=0.0127 \pm 0.0062$ obtained from the $S$--$D$ mixing angle and phase measured by LHCb~\cite{LHCb:2019juy}, for the two solutions of the LCSR form factors~\cite{Gubernari:2022hrq} including the $\pm 1 \sigma$ uncertainties associated with the form-factor parameters and ${\rm Im}(h_0h_1^*)/h^2$. $A_\phi^T$ is linear in ${\rm Im}(h_0h_1^*)/h^2$. }
\label{tab:Toddint}
\end{table}

\section{Comparison with $\bar B\to\Dst\ell^-\bar\nu_\ell$ decay}
\label{sec:Dstcomp}

After integration over $\theta_{\Dst}$ and $\phi_D$, Eq.~\eqref{eq:d6G} reduces to the distribution of $\bar B\to\Dst(\to D\pi)\ell^-\bar\nu_\ell$ in $(\theta_\ell,\theta_V,\chi)$~\cite{Das:2026uyt,Bhattacharya:2026ypa}, evaluated with the $\bar B\to\Done$ helicity amplitudes, where $\theta_V$ is the helicity angle of the $\Dst\to D\pi$ decay and $\theta_{D_1}$ takes its role. The only difference is that all terms describing the alignment of the $\Done$, i.e., those with a non-isotropic dependence on $\theta_{D_1}$, are multiplied by $-\alpha_{D_1}=(|h_0|^2-|h_1|^2)/h^2$. This factor is the analyzing power of $\Done\to\Dst\pi$ for the $\Done$ alignment when the $\Dst$ helicity is not observed. It equals unity for $\Dst\to D\pi$, $1/2$ for a pure $D$ wave and zero for a pure $S$ wave. The twelve angular coefficients of $\bar B\to\Dst\ell^-\bar\nu_\ell$ thus have the counterparts listed in Table~\ref{tab:Dstcomp}. The differential distribution in $q^2$, $A_{FB}^\ell$ and $\widetilde F_L^\ell$ have identical expressions, while all other counterparts are diluted by $-\alpha_{D_1}$, which can be determined from the $\theta_{\Dst}$ distribution (in Eq.~\eqref{eq:dthDst}). Ratios of these observables, such as $S_3^{D_1}/A_C$, are independent of the strong decay and can be compared directly with $\bar B\to\Dst\ell^-\bar\nu_\ell$. This correspondence differs from the limit $\theta_{D_1}\to0$ discussed in Section~\ref{sec:theory}: there the $\Dst$ inherits the helicity of the $\Done$ and $\theta_{\Dst}$ takes the role of $\theta_V$, whereas here the $\Dst\pi$ system is integrated over and the $\Done$ itself takes the role of the $\Dst$.

\begin{table}[t]
\centering
\renewcommand{\arraystretch}{1.3}
\begin{tabular}{l@{\hskip 2em}l@{\hskip 2.5em}l}
\toprule
\multicolumn{1}{c}{$\bar B\to\Done\ell^-\bar\nu_\ell$} & \multicolumn{1}{c}{$\bar B\to\Dst\ell^-\bar\nu_\ell$} & \multicolumn{1}{c}{Relation}\\
\multicolumn{1}{c}{(this work)} & \multicolumn{1}{c}{Refs.~\cite{Kapoor:2024ufg,Bhattacharya:2024zog,Das:2026uyt,Bhattacharya:2026ypa}} & \\
\midrule
$d\Gamma/dq^2$, $R(\Done)$ & $d\Gamma/dq^2$, $R(\Dst)$ & same form in $ H_\lambda$\\
$A_{FB}^\ell$, $\widetilde F_L^\ell$ & $A_{FB}^\ell$, $\widetilde F_L^\ell$ & same form in $ H_\lambda$\\
$F_L^{D_1}$ & $F_L^{\Dst}$ & same form; $\theta_{D_1}$ shape $\times(-\alpha_{D_1})$ \\
$S_3^{D_1}$, $S_9^{D_1}$ & $S_3$, $S_9$ & $\times(-\alpha_{D_1})$\\
$A_C$, $A_T$ & $3\,J_5/(d\Gamma/dq^2)$, $3\,J_7/(d\Gamma/dq^2)$ & $\times(-\alpha_{D_1})$\\
$A_C^\ell$, $A_T^\ell$ & $8\,J_4/(\pi\,d\Gamma/dq^2)$, 
$8\,J_8/(\pi\,d\Gamma/dq^2)$ & $\times(-\alpha_{D_1})$\\
\bottomrule
\end{tabular}
\caption{Observables of $\bar B\to\Done(\to\Dst(\to D\pi)\pi)\ell^-\bar\nu_\ell$ with a counterpart in $\bar B\to\Dst(\to D\pi)\ell^-\bar\nu_\ell$. The counterparts are defined in the same way, with $\theta_{D_1}$ replaced by the helicity angle $\theta_V$ of the $\Dst\to D\pi$ decay; the asymmetries are defined in Eqs.~\eqref{eq:ACdef}--\eqref{eq:ATldef}. Both depend on the same combinations of helicity amplitudes; ``$\times(-\alpha_{D_1})$'' indicates the dilution by the $\Done\to\Dst\pi$ analyzing power of Eq.~\eqref{eq:analysing}.}
\label{tab:Dstcomp}
\end{table}

The remaining observables have no counterpart in $\bar B\to\Dst\ell^-\bar\nu_\ell$, which lacks the second strong decay: the $\theta_{\Dst}$ distribution, which determines $|h_0/h_1|$, and the observables $S_\phi$, $A_\phi^C$ and $A_\phi^T$ in $\phi_D$, which are proportional to $\beta_{D_1}(3F_L^{D_1}-1)$, ${\rm Re}(h_0h_1^*)(3F_L^{D_1}-1)$ and ${\rm Im}(h_0h_1^*)(|H_+|^2-|H_-|^2)$, respectively.
They do not involve new combinations of the $H_\lambda$: every bilinear of the $H_\lambda$ in Appendix~\ref{app:I} already enters the twelve coefficients of $\bar B\to\Dst\ell^-\bar\nu_\ell$. The additional $40-12=28$ independent observables rather measure the same combinations with different weights from the strong decay, and provide consistency checks through Eq.~\eqref{eq:rel}. Ten of them, $I_{30}$--$I_{37}$, $I_{58}$ and $I_{59}$, multiply structures that depend on both $\chi$ and $\phi_D$ and describe correlations between the lepton plane and the $\Dst\to D\pi$ plane; they can only be extracted from a fit in both azimuthal angles. Two features are, however, genuinely new. First, the $\Dst\pi$ system alone gives access to quantities that in $\bar B\to\Dst\ell^-\bar\nu_\ell$ require the lepton angles. For example, $S_\phi$ and $A_\phi^C$ determine $F_L^{D_1}$, and $A_\phi^T$ determines $(|H_+|^2-|H_-|^2)/\mathcal H$, which in $\bar B\to\Dst\ell^-\bar\nu_\ell$ is accessible only through the lepton angle, namely from the term linear in $\cos\theta_\ell$ in Eq.~\eqref{eq:dthl} of the transverse part of the distribution, which for $\kappa\to0$ coincides with $A_{FB}^\ell$. This is possible because the vector polarization of the $\Done$ can be analyzed through the interference of the $S$ and $D$ waves, whereas the vector polarization of the $\Dst$ cannot be analyzed in $\Dst\to D\pi$. These observables require only $q^2$ and the angles of the $\Dst\pi$ system. They are accessible for all lepton flavors, and remain accessible for $\ell=\tau$ in analyses in which the other $B$ meson is fully reconstructed, so that $q=p_B-p_{D_1}$ is known despite the additional neutrinos coming from $\tau$ decays. For $\ell=e,\mu$, their comparison with the lepton-side observables cancels the dependence on the $H_\lambda$: 
\begin{equation}
\label{eq:strongamp_rel}
\frac{ A_\phi^T}{A_{FB}^\ell}\Bigg|_{\kappa\to0}=-\,\frac{2{\rm Im}(h_0h_1^*)}{h^2}, \quad
\frac{A_\phi^C}{S_\phi}=-\frac{2}{\pi}\,{\rm Re}(h_0/h_1), 
\end{equation}
so that the strong-decay parameters can be determined without form-factor inputs. 
Alternatively, the imaginary part of the ratio $h_0/h_1$ 
can be determined without neglecting the charged-lepton mass. 
From the angular coefficients in Appendix~\ref{app:I}, we obtain
\begin{equation}
    \operatorname{Im}\left(\frac{h_0}{h_1}\right)
    = -\frac{4}{3+2\kappa}\frac{I_{16}}{I_{11}} \,,
\end{equation}
provided $I_{11}\neq 0$. Together with the second relation 
in Eq.~\eqref{eq:strongamp_rel}, this allows for a determination of the complex 
ratio $h_0/h_1$ without form-factor input for any lepton flavor. 
While this requires more angular information than the asymmetries considered above, it does not rely on the massless-lepton approximation.

Second, the strong phase of $\Done\to\Dst\pi$ gives rise to the $\hat T$-odd $CP$-even and the $\hat T$-even $CP$-odd functions of Table~\ref{tab:CPclasses}. In $\bar B\to\Dst\ell^-\bar\nu_\ell$, which has no strong phase, every $\hat T$-odd coefficient is $CP$-odd, and there are no $\hat T$-even $CP$-odd ones.

\section{Conclusion}
\label{sec:concl}

In this article, we investigated the complete angular distribution of the $\bar B\to\Done(\to\Dst(\to D\pi)\pi)\ell^-\bar{\nu}_\ell$ decay in the SM. Using the helicity formalism and keeping the full lepton-mass dependence, we expressed the six-fold distribution in terms of 65 angular structures, whose coefficients are given explicitly in terms of the $\bar B\to\Done$ helicity amplitudes and the two couplings $h_0$ and $h_1$ of $\Done\to\Dst\pi$. Since all coefficients are bilinear in only two strong and four helicity amplitudes, they obey 25 linear relations, so that the decay provides 40 linearly independent angular coefficient combinations. We classified them under $CP$ and naive time reversal: 29 are $CP$-averaged observables, and 11 are $CP$ asymmetries, built from 22 $CP$-odd coefficients that vanish in the SM. The strong phase between the $S$ and $D$ waves of $\Done\to\Dst\pi$ gives rise to $\hat T$-odd $CP$-even and $\hat T$-even $CP$-odd observables, which have no analog in $\bar B\to\Dst\ell^-\bar\nu_\ell$. After integration over the $\Dst\to D\pi$ angles, the distribution reduces to that of $\bar B\to\Dst\ell^-\bar\nu_\ell$, with the observables sensitive to the $\Done$ alignment diluted by the analyzing power $-\alpha_{D_1}\equiv (|h_0|^2-|h_1|^2)/(|h_0|^2+2|h_1|^2)$. This factor is non-zero because $\Done\to\Dst\pi$ proceeds mainly through a $D$ wave, as expected in the heavy-quark limit.

As a full angular analysis of this five-body decay may not yet be feasible, we proposed observables that require only one-dimensional fits or event counting in angular regions. These are the uni-angular observables and the asymmetries $A_C$, $A_T$, $A_C^\ell$, $A_T^\ell$, $A_\phi^C$ and $A_\phi^T$. Those built from the $\Dst\pi$ system alone remain accessible for $\ell=\tau$, and suitable ratios (given in Eq.~\eqref{eq:strongamp_rel}) of lepton-side and hadron-side observables determine the strong-decay parameters without form-factor input. Using the LCSR form factors, we find branching fractions of about $0.32$--$0.35\%$ for $\ell=\mu$ and $0.03$--$0.04\%$ for $\ell=\tau$ (including the $\Done\to\Dst\pi$ and $\Dst\to D\pi$ branching fractions) with $\sim \pm 60\%$ uncertainty, and $R(D_1)=0.102\pm0.024$ and $0.114\pm0.011$ for the two LCSR solutions. While $R(D_1)$ has limited sensitivity to the difference
between the two solutions, the angular observables can
distinguish between them: for $\ell=\mu$, Sol-1 and Sol-2 give $\langle F_L^{D_1}\rangle=0.74\pm0.19$ and $0.34\pm0.15$, and for $\ell=\tau$, the $q^2$-integrated $A_{FB}^\ell$ differs even in sign, being $-0.17\pm0.17$ and $0.24\pm0.14$, respectively. With the $S$- and $D$-wave mixing parameters measured by LHCb, the $\hat T$-odd asymmetry $A_\phi^T$ reaches up to about one percent in the SM, providing a direct probe of the strong phase of $\Done\to\Dst\pi$.

These results show that $\bar B\to\Done\ell^-\bar\nu_\ell$ can complement $\bar B\to\Dst\ell^-\bar\nu_\ell$ in tests of lepton-flavor universality and of the hadronic form factors at Belle~II and LHCb, and that its $CP$ asymmetries provide clean null tests of the SM. The framework presented here applies directly to extensions of the SM that modify the existing helicity amplitudes $H_\lambda$ without introducing new amplitudes.

\section*{Acknowledgments}
R.M. and N.D. acknowledge support from the SERB/ANRF Grant SPG/2022/001238. R.M. also acknowledges the DAE-BRNS YSRP grant No. 57/20/02/2024.

{\makeatletter\def\@currentlabel{IV}\label{sec:pheno}\makeatother}

\appendix

\section{Form factors and helicity amplitudes}
\label{app:FF}

The helicity amplitudes are the projections of the $\bar B\to\Done$ matrix element on the $W^*$ polarization vectors; see Eq.~\eqref{eq:Hdef}. To write them down, we first express the matrix element in terms of form factors. We use the definition of Ref.~\cite{Gubernari:2022hrq}, with $\epsilon^{0123}=+1$,
\begin{align}
&\big\langle\Done(p,\varepsilon)\big|\,\bar c\gamma_\mu(1-\gamma_5)b\,\big|\bar B(p+q)\big\rangle\nonumber\\
&\qquad=-i\varepsilon^*_\mu(m_B+m_{D_1})V_1+i(2p+q)_\mu(\varepsilon^*\!\cdot q)\frac{V_2}{m_B+m_{D_1}}\nonumber\\
&\qquad\quad+iq_\mu(\varepsilon^*\!\cdot q)\frac{2m_{D_1}}{q^2}(V_3-V_0)-\epsilon_{\mu\nu\alpha\beta}\,\varepsilon^{*\nu}p^\alpha q^\beta\,\frac{2A}{m_B+m_{D_1}}\,,
\label{eq:FFdef}
\end{align}
where
\begin{equation}
V_3(q^2)=\frac{m_B+m_{D_1}}{2m_{D_1}}\,V_1(q^2)-\frac{m_B-m_{D_1}}{2m_{D_1}}\,V_2(q^2)\,,
\end{equation}
$q=p_B-p_{D_1}$, $\varepsilon$ is the polarization vector of the $\Done$, $A$ is the axial-vector form factor and $V_{0,1,2,3}$ are the vector form factors (since $V_3(0)=V_0(0)$, only four of them are independent). The $\bar B\to D_1'(2430)$ matrix element has the same decomposition, with its own set of form factors~\cite{Gubernari:2022hrq}; it is not needed here. Projecting Eq.~\eqref{eq:FFdef} on the polarization vectors of Eq.~\eqref{eq:polvec}, as in Eq.~\eqref{eq:Hdef}, we obtain, up to a common phase,
\begin{equation}
\begin{aligned}
H_\pm(q^2)&=(m_B+m_{D_1})V_1(q^2)\pm\frac{\sqrt{\lambda_{D_1}(q^2)}}{m_B+m_{D_1}}\,A(q^2)\,,\\
H_0(q^2)&=\frac{m_B+m_{D_1}}{2m_{D_1}\sqrt{q^2}}\Big[-(m_B^2-m_{D_1}^2-q^2)\,V_1(q^2)+\frac{\lambda_{D_1}(q^2)}{(m_B+m_{D_1})^2}\,V_2(q^2)\Big]\,,\\
H_t(q^2)&=-\sqrt{\frac{\lambda_{D_1}(q^2)}{q^2}}\,V_0(q^2)\,,
\end{aligned}
\label{eq:HD1}
\end{equation}
where $\lambda_{D_1}(q^2)\equiv\lambda(m_B^2,m_{D_1}^2,q^2)$. These are the $\bar B\to\Dst$ expressions of Ref.~\cite{Sakaki:2013bfa} with $A_1\to V_1$, $A_2\to V_2$, $A_0\to V_0$ and $V\to-A$. Following Ref.~\cite{Gubernari:2022hrq}, the $q^2$ dependence of each form factor $F\in\{A,V_0,V_1,V_2\}$ is parametrized as
\begin{equation}
F(q^2)=\frac{F(0)}{1-q^2/m_F^2}\Big\{1+\beta_F\big[z(q^2)-z(0)\big]\Big\}\,,\qquad
z(q^2)=\frac{\sqrt{t_+-q^2}-\sqrt{t_+-t_0}}{\sqrt{t_+-q^2}+\sqrt{t_+-t_0}}\,,
\label{eq:zpar}
\end{equation}
with $t_+=(m_B+m_D)^2$ and $t_0=(m_B+m_D)(\sqrt{m_B}-\sqrt{m_D})^2$. The pole masses are those of the lowest-lying $B_c$ states with the quantum numbers of the corresponding current, $m_{V_0}=6.70$~GeV ($0^+$), $m_{V_1}=m_{V_2}=6.33$~GeV ($1^-$) and $m_A=6.74$~GeV ($1^+$), as in Table~3 of Ref.~\cite{Gubernari:2022hrq}. The values of $F(0)$ and $\beta_F$ are taken from Ref.~\cite{Gubernari:2022hrq}, as mentioned in Section~\ref{sec:results}.

\section{\texorpdfstring{Angular distribution for $\bar B\to\Done(\to\Dst(\to D\pi)\pi)\ell^-\bar{\nu}_\ell$}{Angular distribution for B -> D1 l nu}}
\label{app:B}

We start with the general differential decay rate,
\begin{equation}
d\Gamma=\frac{1}{2m_B}\,\overline{|\mathcal M|^2}\,d\Pi_5\,,
\label{eq:dGamma}
\end{equation}
where $\mathcal M$ denotes the decay amplitude, the bar denotes the sum over the lepton spins, and $d\Pi_5$ is the five-body phase-space element. The amplitude is derived in Appendix~\ref{app:amp} and the phase-space element in Appendix~\ref{app:ps}.

\subsection{Decay amplitude}
\label{app:amp}

To calculate the amplitude, we use the process $B^-\to D_1^0\,W^{*-}(\to\ell^-\bar{\nu}_\ell)$ with $D_1^0\to D^{*+}\pi^-$ and $D^{*+}\to D^0\pi^+$. In the $\bar B$ rest frame,
\begin{equation}
p_B=(m_B,0,0,0)\,,\qquad p_{D_1}=(E_{D_1},0,0,|\vec p_{D_1}|)\,,\qquad q=(q_0,0,0,-|\vec p_{D_1}|)\,,
\label{eq:pBframe}
\end{equation}
with $E_{D_1}=(m_B^2+m_{D_1}^2-q^2)/(2m_B)$, $q_0=(m_B^2-m_{D_1}^2+q^2)/(2m_B)$ and $|\vec p_{D_1}|$ given in Eq.~\eqref{eq:Nq2}. Using the Hamiltonian of Eq.~\eqref{eq:Heff}, the amplitude is given by
\begin{equation}
\begin{aligned}
\mathcal M=\frac{G_F}{\sqrt2}\,V_{cb}\sum_{\lambda_{D_1},\lambda_{\Dst}}
&\frac{\langle D\pi|\Dst(\lambda_{\Dst})\rangle\,\langle\Dst(\lambda_{\Dst})\pi|\Done(\lambda_{D_1})\rangle}
{\big(p_{D_1}^2-m_{D_1}^2+im_{D_1}\Gamma_{D_1}\big)\big(p_{\Dst}^2-m_{\Dst}^2+im_{\Dst}\Gamma_{\Dst}\big)}\\
&\times\langle\Done(\lambda_{D_1})|\bar c\gamma_\mu(1-\gamma_5)b|\bar B\rangle\,\bar u_\ell\gamma^\mu(1-\gamma_5)v_{\bar{\nu}}\,,
\end{aligned}
\label{eq:Mfull}
\end{equation}
where the helicities $\lambda_{D_1}$ and $\lambda_{\Dst}$ of the intermediate resonances are summed coherently. The first two factors in the numerator are the strong-decay amplitudes, the third one is the $\bar B\to\Done$ matrix element, and the last one is the leptonic current.

The hadronic and leptonic currents are separated by inserting the completeness relation of the $W^*$ polarization vectors $\bar\epsilon(\lambda)$~\cite{Korner:1989qb},
\begin{equation}
\sum_{\lambda=t,\pm,0}g_{\lambda\lambda}\,\bar\epsilon^{*\mu}(\lambda)\,\bar\epsilon^{\nu}(\lambda)=g^{\mu\nu}\,,\qquad g_{tt}=-g_{\pm\pm}=-g_{00}=1\,,
\label{eq:completeness}
\end{equation}
which gives
\begin{equation}
\langle\Done(\lambda_{D_1})|\bar c\gamma_\mu(1-\gamma_5)b|\bar B\rangle\;\bar u_\ell\gamma^\mu(1-\gamma_5)v_{\bar{\nu}}=\sum_{\lambda=t,\pm,0}g_{\lambda\lambda}\,H^{\lambda_{D_1}}_{\lambda}\,L_\lambda\,,
\label{eq:HL}
\end{equation}
with the hadronic and leptonic helicity amplitudes
\begin{equation}
H^{\lambda_{D_1}}_{\lambda}(q^2)=\bar\epsilon^{*\mu}(\lambda)\,\big\langle\Done(p_{D_1},\varepsilon(\lambda_{D_1}))\big|\,\bar c\gamma_\mu(1-\gamma_5)b\,\big|\bar B(p_B)\big\rangle\,,\qquad
L_\lambda=\bar\epsilon^{\mu}(\lambda)\,\bar u_\ell\gamma_\mu(1-\gamma_5)v_{\bar{\nu}}\,.
\label{eq:Hdef}
\end{equation}
Since the $\bar B$ is spinless, only four hadronic amplitudes are non-zero: $H_\lambda\equiv H^{\lambda}_{\lambda}$ for $\lambda=\pm1,0$ and $H_t\equiv H^{0}_{t}$. We use the polarization vectors of Ref.~\cite{Bhattacharya:2020lfm}, which read in the $\bar B$ rest frame
\begin{equation}
\begin{aligned}
\varepsilon(\pm)&=\frac{1}{\sqrt2}\,(0,1,\pm i,0)\,,&\qquad \varepsilon(0)&=\frac{1}{m_{D_1}}\,(|\vec p_{D_1}|,0,0,E_{D_1})\,,\\
\bar\epsilon(\pm)&=\frac{1}{\sqrt2}\,(0,1,\mp i,0)\,,&\qquad \bar\epsilon(0)&=\frac{1}{\sqrt{q^2}}\,(|\vec p_{D_1}|,0,0,-q_0)\,,\\
&&\qquad \bar\epsilon(t)&=\frac{1}{\sqrt{q^2}}\,(q_0,0,0,-|\vec p_{D_1}|)\,.
\end{aligned}
\label{eq:polvec}
\end{equation}
The $H_\lambda$ in terms of the form factors are given in Appendix~\ref{app:FF}.

The angular dependence follows from the Wigner rotation functions~\cite{Jacob:1959at}. For a particle with spin projection $m$ on $\hat z$ that decays into two particles with helicities $\lambda_1$ and $\lambda_2$, the first of which moves in the direction $(\alpha,\beta)$, the angular part of the amplitude is $D^{J*}_{m,\lambda_1-\lambda_2}(\alpha,\beta,0)=e^{im\alpha}d^{J}_{m,\lambda_1-\lambda_2}(\beta)$. As in Refs.~\cite{Das:2026uyt,Bhattacharya:2026ypa}, the transverse amplitudes enter the helicity sum with a sign $\xi_\lambda$, so that, for a $\Done$ of helicity $\lambda$, Eq.~\eqref{eq:HL} becomes
\begin{equation}
\xi_\lambda\,H_\lambda\,\tilde L_\lambda+\delta_{\lambda0}\,H_t\,\tilde L_t\,,\qquad \xi_{\pm1}=-1\,,\quad \xi_0=\xi_t=+1\,,
\label{eq:xi}
\end{equation}
where $\tilde L_\lambda$ are evaluated with the Jacob--Wick $W^*$ states.

For $W^{*-}\to\ell^-\bar{\nu}_\ell$, the $\ell^-$ moves in the direction $(\chi,\pi-\theta_\ell)$, see Eq.~\eqref{eq:pl}, and the $\bar{\nu}_\ell$ is right-handed. The $W^*$, moving along $-\hat z$, has $m=-\lambda$. For $\lambda_\ell=-1/2$, the leptonic amplitude is proportional to $\mathcal L_\lambda\equiv D^{1*}_{-\lambda,-1}(\chi,\pi-\theta_\ell,0)$. For the helicity-flip configuration $\lambda_\ell=+1/2$, it is proportional to $\sqrt\kappa\,\mathcal L^{+}_\lambda$, with $\mathcal L^{+}_\lambda\equiv D^{1*}_{-\lambda,0}(\chi,\pi-\theta_\ell,0)$, and to $\sqrt\kappa$ for the time-like component. Explicitly,
\begin{equation}
\mathcal L_{\pm1}=\frac{1\mp \cos\theta_\ell}{2}\,e^{\mp i\chi}\,,\quad \mathcal L_0=-\frac{\sin\theta_\ell}{\sqrt2}\,,\qquad
\mathcal L^{+}_{\pm1}=\pm\frac{\sin\theta_\ell}{\sqrt2}\,e^{\mp i\chi}\,,\quad \mathcal L^{+}_0=-\cos\theta_\ell\,.
\label{eq:Lm}
\end{equation}
For $\Done\to\Dst\pi$, the $\Dst$ moves in the direction $(0,\theta_{D_1})$, and
\begin{equation}
\langle\Dst(\lambda')\pi|\Done(\lambda)\rangle=h_{\lambda'}\,d^{\,1}_{\lambda\lambda'}(\theta_{D_1})\equiv Q_{\lambda\lambda'}(\theta_{D_1})\,.
\label{eq:Q}
\end{equation}
Parity conservation gives $h_{-1}=h_{+1}\equiv h_1$~\cite{Jacob:1959at}. In terms of the $S$- and $D$-wave amplitudes~\cite{Chung:2007nn},
\begin{equation}
h_0=\frac{1}{\sqrt3}\Big(A_S-\sqrt2\,A_D\Big)\,,~
h_1=\frac{1}{\sqrt3}\Big(A_S+\frac{1}{\sqrt2}\,A_D\Big)\,,~
|h_0|^2+2|h_1|^2\equiv h^2=|A_S|^2+|A_D|^2\,,
\label{eq:SD}
\end{equation}
so that a pure $S$ ($D$) wave corresponds to $h_0=h_1$ ($h_0=-2h_1$). For $\Dst\to D\pi$, with $\langle D\pi|\Dst(\lambda')\rangle=g_{\Dst D\pi}\,\varepsilon^\alpha(\lambda')(p_D-p_\pi)_\alpha$, the $D$ moves in the direction $(\phi_D,\theta_{\Dst})$ in the $\Dst$ helicity frame, and
\begin{equation}
\langle D\pi|\Dst(\lambda')\rangle=-2g_{\Dst D\pi}\,|\vec p_D|\,K_{\lambda'}\,,\qquad
K_{\pm1}=\mp\frac{\sin\theta_{\Dst}}{\sqrt2}\,e^{\pm i\phi_D}\,,\quad K_0=\cos\theta_{\Dst}\,,
\label{eq:K}
\end{equation}
with $|\vec p_D|$ given below Eq.~\eqref{eq:dPi2}. Summing coherently over the $\Dst$ helicity gives the hadronic factor
\begin{align}
\mathcal C_\lambda&\equiv\sum_{\lambda'=\pm1,0}Q_{\lambda\lambda'}(\theta_{D_1})\,K_{\lambda'}(\theta_{\Dst},\phi_D)\,,\nonumber\\
\label{eq:C}
\mathcal C_{\pm1}&=\mp\frac{1}{\sqrt2}\Big[h_0\sin\theta_{D_1}\cos\theta_{\Dst}+h_1\sin\theta_{\Dst}\big(\cos\theta_{D_1}\cos\phi_D\pm i\sin\phi_D\big)\Big]\,,\\
\mathcal C_{0}&=h_0\cos\theta_{D_1}\cos\theta_{\Dst}-h_1\sin\theta_{D_1}\sin\theta_{\Dst}\cos\phi_D\,. \nonumber
\end{align}
Putting Eqs.~\eqref{eq:xi}, \eqref{eq:Lm} and \eqref{eq:C} together, the amplitude of Eq.~\eqref{eq:Mfull} for $\lambda_\ell=-1/2$ and $\lambda_\ell=+1/2$ is proportional to $\mathcal A_-$ and $\sqrt\kappa\,\mathcal A_+$, respectively, where the helicity-conserving and helicity-flip amplitudes are
\begin{align}
\mathcal A_{-}&=\sum_{\lambda=\pm1,0}\xi_\lambda\,H_\lambda\,\mathcal L_\lambda\,\mathcal C_\lambda
\nonumber\\
&=-\frac{1-\cos\theta_\ell}{2}\,e^{-i\chi}H_{+}\,\mathcal C_{+1}-\frac{\sin\theta_\ell}{\sqrt2}\,H_{0}\,\mathcal C_{0}-\frac{1+\cos\theta_\ell}{2}\,e^{+i\chi}H_{-}\,\mathcal C_{-1}\,,
\label{eq:Aminus}\\[4pt]
\mathcal A_{+}&=\sum_{\lambda=\pm1,0}\xi_\lambda\,H_\lambda\,\mathcal L^{+}_\lambda\,\mathcal C_\lambda+H_t\,\mathcal C_0
\nonumber\\
&=-\frac{\sin\theta_\ell}{\sqrt2}\,e^{-i\chi}H_{+}\,\mathcal C_{+1}+\big(H_t-\cos\theta_\ell\,H_{0}\big)\,\mathcal C_{0}+\frac{\sin\theta_\ell}{\sqrt2}\,e^{+i\chi}H_{-}\,\mathcal C_{-1}\,.
\label{eq:Aplus}
\end{align}
The amplitude modulus squared, summed over the lepton spins, is then
\begin{equation}
\begin{aligned}
\overline{|\mathcal M|^2}&=\frac{2G_F^2|V_{cb}|^2\,g_{\Dst D\pi}^2\,|\vec p_D|^2\;8(q^2-m_\ell^2)}{\big|p_{D_1}^2-m_{D_1}^2+im_{D_1}\Gamma_{D_1}\big|^2\,\big|p_{\Dst}^2-m_{\Dst}^2+im_{\Dst}\Gamma_{\Dst}\big|^2}\;|\widehat{\mathcal M}|^2\,,\\
|\widehat{\mathcal M}|^2&\equiv|\mathcal A_-|^2+\kappa\,|\mathcal A_+|^2\,.
\end{aligned}
\label{eq:M2}
\end{equation}

\subsection{Phase-space elements}
\label{app:ps}

The final state of the $\bar B\to\Done(\to\Dst(\to D\pi)\pi)\ell^-\bar{\nu}_\ell$ decay contains five particles. Using the recursion relation of the phase space, the five-body element in Eq.~\eqref{eq:dGamma} can be decomposed into four two-body elements,
\begin{equation}
\begin{aligned}
d\Pi_5={}&\frac{dq^2}{2\pi}\,\frac{dp_{D_1}^2}{2\pi}\,\frac{dp_{\Dst}^2}{2\pi}\\
&\times d\Pi_2^{B}(\bar B\to\Done W^*)\,d\Pi_2^{D_1}(\Done\to\Dst\pi)\,d\Pi_2^{\Dst}(\Dst\to D\pi)\,d\Pi_2^{W}(W^*\to\ell^-\bar{\nu}_\ell)\,.
\end{aligned}
\label{eq:dPi5}
\end{equation}
Let us consider a general decay $P_0(p_0)\to P_1(p_1)P_2(p_2)$. In the $P_0$ rest frame, its phase-space element is
\begin{equation}
d\Pi_2=\int\frac{d^3p_1}{(2\pi)^32E_1}\,\frac{d^3p_2}{(2\pi)^32E_2}\,(2\pi)^4\delta^4(p_0-p_1-p_2)=\frac{|\vec p_1|}{16\pi^2m_0}\,d\Omega_1\,,
\end{equation}
with
\begin{equation}
|\vec p_1|=\frac{\sqrt{\lambda(m_0^2,m_1^2,m_2^2)}}{2m_0}\,,
\label{eq:dPi2}
\end{equation}
where $d\Omega_1$ is the solid-angle element of $P_1$. Using this result, the four elements in Eq.~\eqref{eq:dPi5} are:
\begin{enumerate}
\item $d\Pi_2^B$: the direction of the $\Done$ in the $\bar B$ rest frame defines $\hat z$ and is integrated over, so that $d\Pi_2^B=|\vec p_{D_1}|/(4\pi m_B)$, with $|\vec p_{D_1}|$ given in Eq.~\eqref{eq:Nq2}.
\item $d\Pi_2^{D_1}$: the azimuth of the $\Dst$ about $\hat z$ fixes the $x$--$z$ plane and is integrated over, so that $d\Pi_2^{D_1}=|\vec p_{\Dst}|\,d\!\cos\theta_{D_1}/(8\pi m_{D_1})$, with $|\vec p_{\Dst}|=\lambda^{1/2}(m_{D_1}^2,m_{\Dst}^2,m_\pi^2)/(2m_{D_1})$.
\item $d\Pi_2^{\Dst}=|\vec p_{D}|\,d\!\cos\theta_{\Dst}\,d\phi_D/(16\pi^2 m_{\Dst})$, with $|\vec p_{D}|=\lambda^{1/2}(m_{\Dst}^2,m_{D}^2,m_\pi^2)/(2m_{\Dst})$.
\item $d\Pi_2^W=(q^2-m_\ell^2)\,d\!\cos\theta_\ell\,d\chi/(32\pi^2q^2)$, where we have used $|\vec p_\ell|=(q^2-m_\ell^2)/(2\sqrt{q^2})$.
\end{enumerate}
In the NWA, the two propagators in Eq.~\eqref{eq:M2} are replaced by
\begin{equation}
\frac{1}{\big|p^2-m^2+im\Gamma\big|^2}\ \to\ \frac{\pi}{m\Gamma}\,\delta(p^2-m^2)\,,
\label{eq:NWA}
\end{equation}
which removes the integrals over $p_{D_1}^2$ and $p_{\Dst}^2$ in Eq.~\eqref{eq:dPi5}. The strong couplings can then be traded for the branching fractions of the two strong decays. From Eqs.~\eqref{eq:Q} and \eqref{eq:K}, the partial widths are
\begin{equation}
\Gamma(\Done\to\Dst\pi)=\frac{|\vec p_{\Dst}|\,\big(|h_0|^2+2|h_1|^2\big)}{24\pi m_{D_1}^2}\,,\qquad
\Gamma(\Dst\to D\pi)=\frac{g_{\Dst D\pi}^2\,|\vec p_D|^3}{6\pi m_{\Dst}^2}\,,
\label{eq:widths}
\end{equation}
where we have used $\sum_{\lambda'}|d^{\,1}_{\lambda\lambda'}(\theta)|^2=1$, so that the first width does not depend on the $\Done$ helicity. Putting together the phase space elements from Eqs.~\eqref{eq:dPi5}--\eqref{eq:NWA}, the widths in Eq.~\eqref{eq:widths} and the amplitude given in Eq.~\eqref{eq:M2} in the decay rate formula (Eq.~\eqref{eq:dGamma}), we obtain
\begin{equation}
\frac{d^6\Gamma}{dq^2\,d\!\cos\theta_\ell\,d\!\cos\theta_{D_1}\,d\!\cos\theta_{\Dst}\,d\chi\,d\phi_D}=\mathcal B_{D_1D^*}\,\frac{27\,\mathcal N(q^2)}{32\pi^2h^2}\;|\widehat{\mathcal M}|^2\,,
\label{eq:dGammaPS}
\end{equation}
with $h^2$, $\mathcal B_{D_1D^*}$ and $\mathcal N(q^2)$ defined in Section~\ref{sec:theory}. All factors of $m_{D_1}$, $m_{\Dst}$, $|\vec p_{\Dst}|$ and $|\vec p_D|$ have canceled. As a check, integrating $|\widehat{\mathcal M}|^2$ over the five angles gives
\begin{equation}
\int d\Omega\,|\widehat{\mathcal M}|^2=\frac{32\pi^2}{27}\,h^2\,\mathcal H(q^2)\,,\qquad
d\Omega\equiv d\!\cos\theta_\ell\,d\!\cos\theta_{D_1}\,d\!\cos\theta_{\Dst}\,d\chi\,d\phi_D\,,
\label{eq:norm}
\end{equation}
with $\mathcal H$ of Eq.~\eqref{eq:dGdq2}, so that Eq.~\eqref{eq:dGammaPS} integrates to $d\Gamma/dq^2$.

\section{Angular coefficients and angular functions}
\label{app:I}

In this appendix, we list the 65 angular coefficients $I_k(q^2)$ of
Eq.~(\ref{eq:d6G}), together with the angular functions $f_k$ that they
multiply. They are given in Table~\ref{tab:fkIk}. The $I_k$ are written in
terms of the helicity amplitudes $H_\lambda$ of Appendix~A and the couplings
$h_0$ and $h_1$ of Eq.~\eqref{eq:Q}. The $I_k$ marked by $\dagger$ vanish in the SM
with relatively real $h_0$ and $h_1$. They need either a new weak phase or a
strong phase between $h_0$ and $h_1$ (see Section~\ref{sec:CP}).

\begingroup
\small
\setlength{\tabcolsep}{6pt}
\renewcommand{\arraystretch}{1.4}
\setlength{\LTcapwidth}{\textwidth}
\begin{longtable}{|c|c|c|}
\hline
 & Coefficient & Angular function \\
 & $I_k(q^2)$ & $f_k(\theta_\ell,\theta_{D_1},\theta_{D^*},\chi,\phi_D)$ \\
\hline\hline
\endfirsthead
\hline
\endhead
\endfoot
\caption{The angular coefficients $I_k$ and the angular functions $f_k$ of
Eq.~(\ref{eq:d6G}), with $\kappa = m_\ell^2/(2q^2)$ and $H_\pm \equiv H_{\pm1}$.
Re and Im act on the products shown. The $I_k$ marked by $\dagger$ vanish for
real $H_\lambda$ and relatively real $h_0$ and $h_1$.}\label{tab:fkIk}
\endlastfoot
$I_{1}$ & \begin{tabular}{@{}c@{}}$\tfrac{1}{32}|h_1|^2\bigl[(3+2\kappa)(|H_+|^2+|H_-|^2)$\\$+4(1+2\kappa)|H_0|^2+16\kappa|H_t|^2\bigr]$\end{tabular} & $\sin^2\theta_{D_1}\,\sin^2\theta_{D^*}$ \\ \hline
$I_{2}$ & $\tfrac{1}{16}|h_0|^2(3+2\kappa)(|H_+|^2+|H_-|^2)$ & $\sin^2\theta_{D_1}\,\cos^2\theta_{D^*}$ \\ \hline
$I_{3}$ & $\tfrac{1}{16}|h_1|^2(3+2\kappa)(|H_+|^2+|H_-|^2)$ & $\cos^2\theta_{D_1}\,\sin^2\theta_{D^*}$ \\ \hline
$I_{4}$ & $\tfrac{1}{4}|h_0|^2\big[(1+2\kappa)|H_0|^2+4\kappa|H_t|^2\big]$ & $\cos^2\theta_{D_1}\,\cos^2\theta_{D^*}$ \\ \hline
$I_{5}$ & \begin{tabular}{@{}c@{}}$\tfrac{1}{32}|h_1|^2\bigl[(1-2\kappa)(|H_+|^2+|H_-|^2)$\\$-4(1-2\kappa)|H_0|^2\bigr]$\end{tabular} & $\cos2\theta_\ell\,\sin^2\theta_{D_1}\,\sin^2\theta_{D^*}$ \\ \hline
$I_{6}$ & $\tfrac{1}{16}|h_0|^2(1-2\kappa)(|H_+|^2+|H_-|^2)$ & $\cos2\theta_\ell\,\sin^2\theta_{D_1}\,\cos^2\theta_{D^*}$ \\ \hline
$I_{7}$ & $\tfrac{1}{16}|h_1|^2(1-2\kappa)(|H_+|^2+|H_-|^2)$ & $\cos2\theta_\ell\,\cos^2\theta_{D_1}\,\sin^2\theta_{D^*}$ \\ \hline
$I_{8}$ & $-\tfrac{1}{4}|h_0|^2(1-2\kappa)|H_0|^2$ & $\cos2\theta_\ell\,\cos^2\theta_{D_1}\,\cos^2\theta_{D^*}$ \\ \hline
$I_{9}$ & $\tfrac{1}{8}|h_1|^2\big[|H_-|^2-|H_+|^2-8\kappa\,\mathrm{Re}(H_0H_t^*)\big]$ & $\cos\theta_\ell\,\sin^2\theta_{D_1}\,\sin^2\theta_{D^*}$ \\ \hline
$I_{10}$ & $\tfrac{1}{4}|h_0|^2(|H_-|^2-|H_+|^2)$ & $\cos\theta_\ell\,\sin^2\theta_{D_1}\,\cos^2\theta_{D^*}$ \\ \hline
$I_{11}$ & $\tfrac{1}{4}|h_1|^2(|H_-|^2-|H_+|^2)$ & $\cos\theta_\ell\,\cos^2\theta_{D_1}\,\sin^2\theta_{D^*}$ \\ \hline
$I_{12}$ & $-2|h_0|^2\kappa\,\mathrm{Re}(H_0H_t^*)$ & $\cos\theta_\ell\,\cos^2\theta_{D_1}\,\cos^2\theta_{D^*}$ \\ \hline
$I_{13}$ & \begin{tabular}{@{}c@{}}$\tfrac{1}{32}\mathrm{Re}(h_0h_1^*)\bigl[(3+2\kappa)(|H_+|^2+|H_-|^2)$\\$-4(1+2\kappa)|H_0|^2-16\kappa|H_t|^2\bigr]$\end{tabular} & $\sin2\theta_{D_1}\sin2\theta_{D^*}\cos\phi_D$ \\ \hline
$I_{14}$ & \begin{tabular}{@{}c@{}}$\tfrac{1}{32}\mathrm{Re}(h_0h_1^*)\bigl[(1-2\kappa)(|H_+|^2+|H_-|^2)$\\$+4(1-2\kappa)|H_0|^2\bigr]$\end{tabular} & $\cos2\theta_\ell\sin2\theta_{D_1}\sin2\theta_{D^*}\cos\phi_D$ \\ \hline
$I_{15}$ & $\tfrac{1}{8}\mathrm{Re}(h_0h_1^*)\big[|H_-|^2+8\kappa\,\mathrm{Re}(H_0H_t^*)-|H_+|^2\big]$ & $\cos\theta_\ell\,\sin2\theta_{D_1}\sin2\theta_{D^*}\cos\phi_D$ \\ \hline
$I_{16}^\dagger$ & $\tfrac{1}{16}\mathrm{Im}(h_0h_1^*)(3+2\kappa)(|H_+|^2-|H_-|^2)$ & $\sin\theta_{D_1}\sin2\theta_{D^*}\sin\phi_D$ \\ \hline
$I_{17}^\dagger$ & $\tfrac{1}{16}\mathrm{Im}(h_0h_1^*)(1-2\kappa)(|H_+|^2-|H_-|^2)$ & $\cos2\theta_\ell\,\sin\theta_{D_1}\sin2\theta_{D^*}\sin\phi_D$ \\ \hline
$I_{18}^\dagger$ & $-\tfrac{1}{4}\mathrm{Im}(h_0h_1^*)(|H_+|^2+|H_-|^2)$ & $\cos\theta_\ell\,\sin\theta_{D_1}\sin2\theta_{D^*}\sin\phi_D$ \\ \hline
$I_{19}$ & \begin{tabular}{@{}c@{}}$\tfrac{1}{32}|h_1|^2\bigl[4(1+2\kappa)|H_0|^2$\\$+16\kappa|H_t|^2-(3+2\kappa)(|H_+|^2+|H_-|^2)\bigr]$\end{tabular} & $\sin^2\theta_{D_1}\,\sin^2\theta_{D^*}\cos2\phi_D$ \\ \hline
$I_{20}$ & \begin{tabular}{@{}c@{}}$-\tfrac{1}{32}|h_1|^2\bigl[(1-2\kappa)(|H_+|^2+|H_-|^2)$\\$+4(1-2\kappa)|H_0|^2\bigr]$\end{tabular} & $\cos2\theta_\ell\,\sin^2\theta_{D_1}\,\sin^2\theta_{D^*}\cos2\phi_D$ \\ \hline
$I_{21}$ & $\tfrac{1}{8}|h_1|^2\big[|H_+|^2-|H_-|^2-8\kappa\,\mathrm{Re}(H_0H_t^*)\big]$ & $\cos\theta_\ell\,\sin^2\theta_{D_1}\,\sin^2\theta_{D^*}\cos2\phi_D$ \\ \hline
$I_{22}$ & \begin{tabular}{@{}c@{}}$\tfrac{1}{8}|h_1|^2\bigl[\mathrm{Re}(H_+H_0^*)-\mathrm{Re}(H_-H_0^*)$\\$-2\kappa\big(\mathrm{Re}(H_+H_t^*)+\mathrm{Re}(H_-H_t^*)\big)\bigr]$\end{tabular} & $\sin\theta_\ell\sin2\theta_{D_1}\,\sin^2\theta_{D^*}\cos\chi$ \\ \hline
$I_{23}$ & \begin{tabular}{@{}c@{}}$\tfrac{1}{4}|h_0|^2\bigl[\mathrm{Re}(H_-H_0^*)$\\$+2\kappa\big(\mathrm{Re}(H_+H_t^*)+\mathrm{Re}(H_-H_t^*)\big)-\mathrm{Re}(H_+H_0^*)\bigr]$\end{tabular} & $\sin\theta_\ell\sin2\theta_{D_1}\,\cos^2\theta_{D^*}\cos\chi$ \\ \hline
$I_{24}$ & $-\tfrac{1}{16}|h_1|^2(1-2\kappa)\big(\mathrm{Re}(H_+H_0^*)+\mathrm{Re}(H_-H_0^*)\big)$ & $\sin2\theta_\ell\sin2\theta_{D_1}\,\sin^2\theta_{D^*}\cos\chi$ \\ \hline
$I_{25}$ & $\tfrac{1}{8}|h_0|^2(1-2\kappa)\big(\mathrm{Re}(H_+H_0^*)+\mathrm{Re}(H_-H_0^*)\big)$ & $\sin2\theta_\ell\sin2\theta_{D_1}\,\cos^2\theta_{D^*}\cos\chi$ \\ \hline
$I_{26}^\dagger$ & \begin{tabular}{@{}c@{}}$\tfrac{1}{8}|h_1|^2\bigl[\mathrm{Im}(H_+H_0^*)+\mathrm{Im}(H_-H_0^*)$\\$+2\kappa\big(\mathrm{Im}(H_-H_t^*)-\mathrm{Im}(H_+H_t^*)\big)\bigr]$\end{tabular} & $\sin\theta_\ell\sin2\theta_{D_1}\,\sin^2\theta_{D^*}\sin\chi$ \\ \hline
$I_{27}^\dagger$ & \begin{tabular}{@{}c@{}}$\tfrac{1}{4}|h_0|^2\bigl[2\kappa\big(\mathrm{Im}(H_+H_t^*)-\mathrm{Im}(H_-H_t^*)\big)$\\$-\mathrm{Im}(H_+H_0^*)-\mathrm{Im}(H_-H_0^*)\bigr]$\end{tabular} & $\sin\theta_\ell\sin2\theta_{D_1}\,\cos^2\theta_{D^*}\sin\chi$ \\ \hline
$I_{28}^\dagger$ & $\tfrac{1}{16}|h_1|^2(1-2\kappa)\big(\mathrm{Im}(H_-H_0^*)-\mathrm{Im}(H_+H_0^*)\big)$ & $\sin2\theta_\ell\sin2\theta_{D_1}\,\sin^2\theta_{D^*}\sin\chi$ \\ \hline
$I_{29}^\dagger$ & $\tfrac{1}{8}|h_0|^2(1-2\kappa)\big(\mathrm{Im}(H_+H_0^*)-\mathrm{Im}(H_-H_0^*)\big)$ & $\sin2\theta_\ell\sin2\theta_{D_1}\,\cos^2\theta_{D^*}\sin\chi$ \\ \hline
$I_{30}$ & \begin{tabular}{@{}c@{}}$\tfrac{1}{8}\mathrm{Re}(h_0h_1^*)\bigl[\mathrm{Re}(H_-H_0^*)$\\$+2\kappa\big(\mathrm{Re}(H_+H_t^*)+\mathrm{Re}(H_-H_t^*)\big)-\mathrm{Re}(H_+H_0^*)\bigr]$\end{tabular} & \begin{tabular}{@{}c@{}}$\sin\theta_\ell(2\cos\theta_{D_1}-1)(1+\cos\theta_{D_1})$\\$\times\sin2\theta_{D^*}\cos(\chi-\phi_D)$\end{tabular} \\ \hline
$I_{31}^\dagger$ & \begin{tabular}{@{}c@{}}$\tfrac{1}{8}\mathrm{Im}(h_0h_1^*)\bigl[\mathrm{Im}(H_-H_0^*)$\\$+2\kappa\big(\mathrm{Im}(H_+H_t^*)+\mathrm{Im}(H_-H_t^*)\big)-\mathrm{Im}(H_+H_0^*)\bigr]$\end{tabular} & \begin{tabular}{@{}c@{}}$\sin\theta_\ell(1+\cos\theta_{D_1})$\\$\times\sin2\theta_{D^*}\cos(\chi-\phi_D)$\end{tabular} \\ \hline
$I_{32}$ & $\tfrac{1}{16}\mathrm{Re}(h_0h_1^*)(1-2\kappa)\big(\mathrm{Re}(H_+H_0^*)+\mathrm{Re}(H_-H_0^*)\big)$ & \begin{tabular}{@{}c@{}}$\sin2\theta_\ell(2\cos\theta_{D_1}-1)(1+\cos\theta_{D_1})$\\$\times\sin2\theta_{D^*}\cos(\chi-\phi_D)$\end{tabular} \\ \hline
$I_{33}^\dagger$ & $\tfrac{1}{16}\mathrm{Im}(h_0h_1^*)(1-2\kappa)\big(\mathrm{Im}(H_+H_0^*)+\mathrm{Im}(H_-H_0^*)\big)$ & \begin{tabular}{@{}c@{}}$\sin2\theta_\ell(1+\cos\theta_{D_1})$\\$\times\sin2\theta_{D^*}\cos(\chi-\phi_D)$\end{tabular} \\ \hline
$I_{34}^\dagger$ & \begin{tabular}{@{}c@{}}$\tfrac{1}{8}\mathrm{Re}(h_0h_1^*)\bigl[2\kappa\big(\mathrm{Im}(H_+H_t^*)-\mathrm{Im}(H_-H_t^*)\big)$\\$-\mathrm{Im}(H_+H_0^*)-\mathrm{Im}(H_-H_0^*)\bigr]$\end{tabular} & \begin{tabular}{@{}c@{}}$\sin\theta_\ell(2\cos\theta_{D_1}-1)(1+\cos\theta_{D_1})$\\$\times\sin2\theta_{D^*}\sin(\chi-\phi_D)$\end{tabular} \\ \hline
$I_{35}^\dagger$ & \begin{tabular}{@{}c@{}}$\tfrac{1}{8}\mathrm{Im}(h_0h_1^*)\bigl[\mathrm{Re}(H_+H_0^*)+\mathrm{Re}(H_-H_0^*)$\\$+2\kappa\big(\mathrm{Re}(H_-H_t^*)-\mathrm{Re}(H_+H_t^*)\big)\bigr]$\end{tabular} & \begin{tabular}{@{}c@{}}$\sin\theta_\ell(1+\cos\theta_{D_1})$\\$\times\sin2\theta_{D^*}\sin(\chi-\phi_D)$\end{tabular} \\ \hline
$I_{36}^\dagger$ & $\tfrac{1}{16}\mathrm{Re}(h_0h_1^*)(1-2\kappa)\big(\mathrm{Im}(H_+H_0^*)-\mathrm{Im}(H_-H_0^*)\big)$ & \begin{tabular}{@{}c@{}}$\sin2\theta_\ell(2\cos\theta_{D_1}-1)(1+\cos\theta_{D_1})$\\$\times\sin2\theta_{D^*}\sin(\chi-\phi_D)$\end{tabular} \\ \hline
$I_{37}^\dagger$ & $\tfrac{1}{16}\mathrm{Im}(h_0h_1^*)(1-2\kappa)\big(\mathrm{Re}(H_-H_0^*)-\mathrm{Re}(H_+H_0^*)\big)$ & \begin{tabular}{@{}c@{}}$\sin2\theta_\ell(1+\cos\theta_{D_1})$\\$\times\sin2\theta_{D^*}\sin(\chi-\phi_D)$\end{tabular} \\ \hline
$I_{38}$ & \begin{tabular}{@{}c@{}}$\tfrac{1}{8}\mathrm{Re}(h_0h_1^*)\bigl[\mathrm{Re}(H_+H_0^*)-\mathrm{Re}(H_-H_0^*)$\\$-2\kappa\big(\mathrm{Re}(H_+H_t^*)+\mathrm{Re}(H_-H_t^*)\big)\bigr]$\end{tabular} & \begin{tabular}{@{}c@{}}$\sin\theta_\ell(1-\cos\theta_{D_1})(2\cos\theta_{D_1}+1)$\\$\times\sin2\theta_{D^*}\cos(\chi+\phi_D)$\end{tabular} \\ \hline
$I_{39}^\dagger$ & \begin{tabular}{@{}c@{}}$\tfrac{1}{8}\mathrm{Im}(h_0h_1^*)\bigl[\mathrm{Im}(H_-H_0^*)$\\$+2\kappa\big(\mathrm{Im}(H_+H_t^*)+\mathrm{Im}(H_-H_t^*)\big)-\mathrm{Im}(H_+H_0^*)\bigr]$\end{tabular} & \begin{tabular}{@{}c@{}}$\sin\theta_\ell(1-\cos\theta_{D_1})$\\$\times\sin2\theta_{D^*}\cos(\chi+\phi_D)$\end{tabular} \\ \hline
$I_{40}$ & $-\tfrac{1}{16}\mathrm{Re}(h_0h_1^*)(1-2\kappa)\big(\mathrm{Re}(H_+H_0^*)+\mathrm{Re}(H_-H_0^*)\big)$ & \begin{tabular}{@{}c@{}}$\sin2\theta_\ell(1-\cos\theta_{D_1})(2\cos\theta_{D_1}+1)$\\$\times\sin2\theta_{D^*}\cos(\chi+\phi_D)$\end{tabular} \\ \hline
$I_{41}^\dagger$ & $\tfrac{1}{16}\mathrm{Im}(h_0h_1^*)(1-2\kappa)\big(\mathrm{Im}(H_+H_0^*)+\mathrm{Im}(H_-H_0^*)\big)$ & \begin{tabular}{@{}c@{}}$\sin2\theta_\ell(1-\cos\theta_{D_1})$\\$\times\sin2\theta_{D^*}\cos(\chi+\phi_D)$\end{tabular} \\ \hline
$I_{42}^\dagger$ & \begin{tabular}{@{}c@{}}$\tfrac{1}{8}\mathrm{Re}(h_0h_1^*)\bigl[\mathrm{Im}(H_+H_0^*)+\mathrm{Im}(H_-H_0^*)$\\$+2\kappa\big(\mathrm{Im}(H_-H_t^*)-\mathrm{Im}(H_+H_t^*)\big)\bigr]$\end{tabular} & \begin{tabular}{@{}c@{}}$\sin\theta_\ell(1-\cos\theta_{D_1})(2\cos\theta_{D_1}+1)$\\$\times\sin2\theta_{D^*}\sin(\chi+\phi_D)$\end{tabular} \\ \hline
$I_{43}^\dagger$ & \begin{tabular}{@{}c@{}}$\tfrac{1}{8}\mathrm{Im}(h_0h_1^*)\bigl[\mathrm{Re}(H_+H_0^*)+\mathrm{Re}(H_-H_0^*)$\\$+2\kappa\big(\mathrm{Re}(H_-H_t^*)-\mathrm{Re}(H_+H_t^*)\big)\bigr]$\end{tabular} & \begin{tabular}{@{}c@{}}$\sin\theta_\ell(1-\cos\theta_{D_1})$\\$\times\sin2\theta_{D^*}\sin(\chi+\phi_D)$\end{tabular} \\ \hline
$I_{44}^\dagger$ & $\tfrac{1}{16}\mathrm{Re}(h_0h_1^*)(1-2\kappa)\big(\mathrm{Im}(H_-H_0^*)-\mathrm{Im}(H_+H_0^*)\big)$ & \begin{tabular}{@{}c@{}}$\sin2\theta_\ell(1-\cos\theta_{D_1})(2\cos\theta_{D_1}+1)$\\$\times\sin2\theta_{D^*}\sin(\chi+\phi_D)$\end{tabular} \\ \hline
$I_{45}^\dagger$ & $\tfrac{1}{16}\mathrm{Im}(h_0h_1^*)(1-2\kappa)\big(\mathrm{Re}(H_-H_0^*)-\mathrm{Re}(H_+H_0^*)\big)$ & \begin{tabular}{@{}c@{}}$\sin2\theta_\ell(1-\cos\theta_{D_1})$\\$\times\sin2\theta_{D^*}\sin(\chi+\phi_D)$\end{tabular} \\ \hline
$I_{46}$ & \begin{tabular}{@{}c@{}}$\tfrac{1}{8}|h_1|^2\bigl[\mathrm{Re}(H_+H_0^*)-\mathrm{Re}(H_-H_0^*)$\\$-2\kappa\big(\mathrm{Re}(H_+H_t^*)+\mathrm{Re}(H_-H_t^*)\big)\bigr]$\end{tabular} & \begin{tabular}{@{}c@{}}$\sin\theta_\ell\,\sin\theta_{D_1}(1+\cos\theta_{D_1})\,\sin^2\theta_{D^*}$\\$\times\cos(\chi-2\phi_D)$\end{tabular} \\ \hline
$I_{47}$ & $-\tfrac{1}{16}|h_1|^2(1-2\kappa)\big(\mathrm{Re}(H_+H_0^*)+\mathrm{Re}(H_-H_0^*)\big)$ & \begin{tabular}{@{}c@{}}$\sin2\theta_\ell\,\sin\theta_{D_1}(1+\cos\theta_{D_1})\,\sin^2\theta_{D^*}$\\$\times\cos(\chi-2\phi_D)$\end{tabular} \\ \hline
$I_{48}^\dagger$ & \begin{tabular}{@{}c@{}}$\tfrac{1}{8}|h_1|^2\bigl[\mathrm{Im}(H_+H_0^*)+\mathrm{Im}(H_-H_0^*)$\\$+2\kappa\big(\mathrm{Im}(H_-H_t^*)-\mathrm{Im}(H_+H_t^*)\big)\bigr]$\end{tabular} & \begin{tabular}{@{}c@{}}$\sin\theta_\ell\,\sin\theta_{D_1}(1+\cos\theta_{D_1})\,\sin^2\theta_{D^*}$\\$\times\sin(\chi-2\phi_D)$\end{tabular} \\ \hline
$I_{49}^\dagger$ & $\tfrac{1}{16}|h_1|^2(1-2\kappa)\big(\mathrm{Im}(H_-H_0^*)-\mathrm{Im}(H_+H_0^*)\big)$ & \begin{tabular}{@{}c@{}}$\sin2\theta_\ell\,\sin\theta_{D_1}(1+\cos\theta_{D_1})\,\sin^2\theta_{D^*}$\\$\times\sin(\chi-2\phi_D)$\end{tabular} \\ \hline
$I_{50}$ & \begin{tabular}{@{}c@{}}$\tfrac{1}{8}|h_1|^2\bigl[\mathrm{Re}(H_-H_0^*)$\\$+2\kappa\big(\mathrm{Re}(H_+H_t^*)+\mathrm{Re}(H_-H_t^*)\big)-\mathrm{Re}(H_+H_0^*)\bigr]$\end{tabular} & \begin{tabular}{@{}c@{}}$\sin\theta_\ell\,\sin\theta_{D_1}(1-\cos\theta_{D_1})\,\sin^2\theta_{D^*}$\\$\times\cos(\chi+2\phi_D)$\end{tabular} \\ \hline
$I_{51}$ & $\tfrac{1}{16}|h_1|^2(1-2\kappa)\big(\mathrm{Re}(H_+H_0^*)+\mathrm{Re}(H_-H_0^*)\big)$ & \begin{tabular}{@{}c@{}}$\sin2\theta_\ell\,\sin\theta_{D_1}(1-\cos\theta_{D_1})\,\sin^2\theta_{D^*}$\\$\times\cos(\chi+2\phi_D)$\end{tabular} \\ \hline
$I_{52}^\dagger$ & \begin{tabular}{@{}c@{}}$\tfrac{1}{8}|h_1|^2\bigl[2\kappa\big(\mathrm{Im}(H_+H_t^*)-\mathrm{Im}(H_-H_t^*)\big)$\\$-\mathrm{Im}(H_+H_0^*)-\mathrm{Im}(H_-H_0^*)\bigr]$\end{tabular} & \begin{tabular}{@{}c@{}}$\sin\theta_\ell\,\sin\theta_{D_1}(1-\cos\theta_{D_1})\,\sin^2\theta_{D^*}$\\$\times\sin(\chi+2\phi_D)$\end{tabular} \\ \hline
$I_{53}^\dagger$ & $\tfrac{1}{16}|h_1|^2(1-2\kappa)\big(\mathrm{Im}(H_+H_0^*)-\mathrm{Im}(H_-H_0^*)\big)$ & \begin{tabular}{@{}c@{}}$\sin2\theta_\ell\,\sin\theta_{D_1}(1-\cos\theta_{D_1})\,\sin^2\theta_{D^*}$\\$\times\sin(\chi+2\phi_D)$\end{tabular} \\ \hline
$I_{54}$ & $\tfrac{1}{8}|h_1|^2(1-2\kappa)\,\mathrm{Re}(H_+H_-^*)$ & $\sin^2\theta_\ell\,\sin^2\theta_{D_1}\,\sin^2\theta_{D^*}\cos2\chi$ \\ \hline
$I_{55}$ & $-\tfrac{1}{4}|h_0|^2(1-2\kappa)\,\mathrm{Re}(H_+H_-^*)$ & $\sin^2\theta_\ell\,\sin^2\theta_{D_1}\,\cos^2\theta_{D^*}\cos2\chi$ \\ \hline
$I_{56}^\dagger$ & $\tfrac{1}{8}|h_1|^2(1-2\kappa)\,\mathrm{Im}(H_+H_-^*)$ & $\sin^2\theta_\ell\,\sin^2\theta_{D_1}\,\sin^2\theta_{D^*}\sin2\chi$ \\ \hline
$I_{57}^\dagger$ & $-\tfrac{1}{4}|h_0|^2(1-2\kappa)\,\mathrm{Im}(H_+H_-^*)$ & $\sin^2\theta_\ell\,\sin^2\theta_{D_1}\,\cos^2\theta_{D^*}\sin2\chi$ \\ \hline
$I_{58}$ & $-\tfrac{1}{8}\mathrm{Re}(h_0h_1^*)(1-2\kappa)\,\mathrm{Re}(H_+H_-^*)$ & \begin{tabular}{@{}c@{}}$\sin^2\theta_\ell\,\sin\theta_{D_1}(1+\cos\theta_{D_1})$\\$\times\sin2\theta_{D^*}\cos(2\chi-\phi_D)$\end{tabular} \\ \hline
$I_{59}^\dagger$ & $-\tfrac{1}{8}\mathrm{Re}(h_0h_1^*)(1-2\kappa)\,\mathrm{Im}(H_+H_-^*)$ & \begin{tabular}{@{}c@{}}$\sin^2\theta_\ell\,\sin\theta_{D_1}(1+\cos\theta_{D_1})$\\$\times\sin2\theta_{D^*}\sin(2\chi-\phi_D)$\end{tabular} \\ \hline
$I_{60}$ & $\tfrac{1}{8}\mathrm{Re}(h_0h_1^*)(1-2\kappa)\,\mathrm{Re}(H_+H_-^*)$ & \begin{tabular}{@{}c@{}}$\sin^2\theta_\ell\,\sin\theta_{D_1}(1-\cos\theta_{D_1})$\\$\times\sin2\theta_{D^*}\cos(2\chi+\phi_D)$\end{tabular} \\ \hline
$I_{61}^\dagger$ & $\tfrac{1}{8}\mathrm{Re}(h_0h_1^*)(1-2\kappa)\,\mathrm{Im}(H_+H_-^*)$ & \begin{tabular}{@{}c@{}}$\sin^2\theta_\ell\,\sin\theta_{D_1}(1-\cos\theta_{D_1})$\\$\times\sin2\theta_{D^*}\sin(2\chi+\phi_D)$\end{tabular} \\ \hline
$I_{62}$ & $-\tfrac{1}{16}|h_1|^2(1-2\kappa)\,\mathrm{Re}(H_+H_-^*)$ & \begin{tabular}{@{}c@{}}$\sin^2\theta_\ell(1+\cos\theta_{D_1})^2\,\sin^2\theta_{D^*}$\\$\times\cos(2\chi-2\phi_D)$\end{tabular} \\ \hline
$I_{63}^\dagger$ & $-\tfrac{1}{16}|h_1|^2(1-2\kappa)\,\mathrm{Im}(H_+H_-^*)$ & \begin{tabular}{@{}c@{}}$\sin^2\theta_\ell(1+\cos\theta_{D_1})^2\,\sin^2\theta_{D^*}$\\$\times\sin(2\chi-2\phi_D)$\end{tabular} \\ \hline
$I_{64}$ & $-\tfrac{1}{16}|h_1|^2(1-2\kappa)\,\mathrm{Re}(H_+H_-^*)$ & \begin{tabular}{@{}c@{}}$\sin^2\theta_\ell(1-\cos\theta_{D_1})^2\,\sin^2\theta_{D^*}$\\$\times\cos(2\chi+2\phi_D)$\end{tabular} \\ \hline
$I_{65}^\dagger$ & $-\tfrac{1}{16}|h_1|^2(1-2\kappa)\,\mathrm{Im}(H_+H_-^*)$ & \begin{tabular}{@{}c@{}}$\sin^2\theta_\ell(1-\cos\theta_{D_1})^2\,\sin^2\theta_{D^*}$\\$\times\sin(2\chi+2\phi_D)$\end{tabular} \\ \hline
\end{longtable}
\endgroup

\bibliography{refs_tf}
\end{document}